\documentclass{article}
\usepackage{amsmath, amssymb, amsfonts, mathtools, latexsym}
\usepackage{graphicx, epsfig, psfrag, subcaption, float}
\usepackage{authblk, booktabs, multirow, color, enumitem}
\usepackage{listings, xcolor, geometry, algorithm, algpseudocode}
\usepackage[hidelinks]{hyperref}
\usepackage{setspace}
\usepackage{tikz}
\usetikzlibrary{positioning,arrows.meta}

\newtheorem{theorem}{Theorem}

\newtheorem{remark}[theorem]{Remark}

\newcommand{\IG}{\mathrm{Inverse\text{-}Gamma}}

\begin{document}

\doublespacing
\allowdisplaybreaks

\title{\textbf{Regularizing Improper Priors in Bayesian Inference via $K$-Fold Three-Stage Updating}}

\author[1]{Luai Al-Labadi\thanks{luai.allabadi@utoronto.ca}}
\author[2]{Ayman Alzaatreh}

\affil[1]{Department of Mathematical \& Computational Sciences, University of Toronto Mississauga, Ontario, Canada}
\affil[2]{Department of Mathematics and Statistics, American University of Sharjah, Sharjah, UAE}

\date{}
\maketitle

\pagestyle{myheadings} \markboth{} {$K$-Fold Regularization of Improper Priors}

\begin{abstract}
\noindent This paper introduces a three-stage Bayesian updating framework for refining Bayesian analyses that begin with improper priors. The dataset is partitioned into $K$ equally (or nearly equally) sized folds through three systematic steps: (1) deriving interim posteriors for each fold using the improper prior, (2) updating these posteriors with $K-2$ additional folds to construct final posterior distributions, and (3) validating model performance using the remaining fold through posterior predictive evaluation. The first stage produces a proper data-dependent training posterior, which makes subsequent evidence measures well-defined in settings where the original improper prior cannot be used directly. The contribution lies in combining this established training-posterior idea with a systematic $K$-fold updating and predictive-validation scheme for evidence assessment. The framework accommodates a broad class of likelihood models while addressing the challenges associated with improper priors. We investigate how the number of folds $K$ influences posterior stability using a theoretical variance approximation together with simulation evidence. The proposed methodology is illustrated through a Bayesian one-sample $t$-test for the normal mean, and its performance is further assessed through an empirical relative belief (RB) power study.
\end{abstract}

\vspace{9pt}

\noindent\textsc{Keywords:} Bayesian updating; cross-validation; improper priors; one-sample test; relative belief ratio.

\vspace{9pt}

\noindent\textsc{MSC 2020:} 62F15, 62F03

\section{Introduction}

Bayesian analysis provides a principled framework for statistical inference by enabling the continuous updating of beliefs about model parameters as new data become available. This process is governed by Bayes' theorem, which combines prior beliefs about the parameters with the likelihood of observed data to derive the posterior distribution (Gelman et al., 2013).

Mathematically, let $y=(y_1,\ldots,y_n)$ denote an independent random sample drawn from a statistical model defined by the density function $\{f(y\mid\theta)=f_\theta(y):\theta\in\Theta\}$, where $\Theta$ represents the parameter space. Let $\pi(\theta)$ denote a prior distribution on $\Theta$. After observing data $y$, the posterior distribution is given by
$$
\pi(\theta\mid y)=\frac{f(y\mid\theta)\pi(\theta)}{m(y)},
\qquad
m(y)=\int_\Theta f_\theta(y)\pi(\theta)\,d\theta.
$$

The choice of prior distribution $\pi(\theta)$ is a critical component of Bayesian analysis. Priors encode initial beliefs about parameters before observing data, and the posterior distribution can be sensitive to this choice. When prior information is limited or subjective, improper priors, such as flat or non-informative priors, are often employed. While these priors are typically not normalizable and thus do not qualify as proper probability distributions, they facilitate inference that is primarily data-driven (Berger, 1985; Kass and Wasserman, 1996; Dey et al., 1997; Berger et al., 2024). However, improper priors must be handled with caution, as they can lead to challenges in ensuring well-defined posterior distributions and meaningful inference (Robert, 2007; Taraldsen, 2021).

The idea of using part of the likelihood information to obtain a proper
prior-like object from an improper prior is connected to the established
literature on training-sample and objective Bayesian methods. Important
examples include partial Bayes factors, intrinsic Bayes factors, fractional
Bayes factors, and expected-posterior-prior constructions; see, for example,
O'Hagan (1995), Kass and Raftery (1995), Berger and Pericchi (2004),
Garc\'ia-Donato and Chen (2005), and related references. In particular,
intrinsic Bayes factor methodology uses training samples to obtain proper
distributions from default improper priors and typically reduces dependence
on a single training sample through averaging or related constructions; see
Berger and Pericchi (1996, 2004). A common principle in this literature is to
use a minimal training sample, namely a sample just large enough to make the
required posterior proper. In particular,
Berger and Pericchi (2004) study training samples in objective Bayesian model
selection and show that both the choice and the information content of a
training sample can be consequential. The proposed framework is related to
this training-sample literature, but it addresses a different inferential
objective. The goal here is not objective Bayesian model selection through an
intrinsic Bayes factor, but the construction of a proper reference
distribution that permits evidence assessment through relative belief ratios
and their associated strengths. To this end, the proposed method embeds the
training-posterior idea in a $K$-fold three-stage construction that explicitly
separates the formation of a proper data-dependent training posterior, the
subsequent Bayesian update used for the main inference, and held-out
predictive validation. Thus, although the general principle of using training
data to obtain propriety is not new, its integration with $K$-fold predictive
assessment and relative-belief evidence provides the distinctive inferential
role of the present framework.

An essential component of Bayesian analysis is the posterior predictive distribution, which plays a central role in model checking and predictive validation. For observed data $y$, the posterior predictive distribution of a future observation $y_{\text{new}}$ is
$$
\pi(y_{\text{new}}\mid y)=\int \pi(y_{\text{new}}\mid\theta)\pi(\theta\mid y)\,d\theta,
$$
where $y_{\text{new}}$ denotes a future or held-out observation. By combining parameter uncertainty with the data-generating model, the posterior predictive distribution provides a natural mechanism for evaluating predictive performance. This use of held-out predictive performance is also related to the prequential perspective of Dawid (1984), in which statistical procedures are evaluated through their predictive distributions for observations. The role of prediction here is more limited: predictive performance is used as a validation criterion for the fold-based construction, whereas the ultimate inferential objective in the applications below is evidence assessment through quantities such as the relative belief ratio. This idea is used directly in the proposed framework, where posterior predictive accuracy is assessed in the validation stage of the three-stage updating procedure.

To validate and improve Bayesian models, cross-validation techniques, such as $K$-fold cross-validation, are widely utilized. In $K$-fold cross-validation, the data are partitioned into $K$ equally or nearly equally sized folds, with the model iteratively trained on $K-1$ folds and validated on the remaining fold. This approach mitigates overfitting and provides a robust evaluation of the model's performance on unseen data (Stone, 1974). In the context of Bayesian inference with improper priors, $K$-fold cross-validation provides a mechanism for examining how the posterior update behaves across different data subsets while balancing predictive assessment and posterior stability (Vehtari et al., 2017).

In this paper, we introduce a three-stage Bayesian updating methodology designed to address the challenges posed by improper priors and enhance model evaluation through $K$-fold cross-validation. The proposed approach unfolds in three steps. In the first stage, an interim posterior is computed by updating the improper prior using a single fold of the data. This interim posterior is then treated as a proper training posterior. The second stage updates the interim posterior using $K-2$ additional folds, resulting in a more stable and refined posterior distribution. The final stage utilizes the last fold for posterior predictive validation. We assess predictive accuracy primarily by the mean squared error (MSE), while noting that other predictive scoring rules may also be used. The MSE is used only to compare the held-out predictive performance of the candidate fold constructions; it is not the loss function for the subsequent hypothesis test. The construction requires $K\geq 3$, since one fold is used for Stage I, one fold is reserved for Stage III, and at least one fold remains for Stage II.

Since the Stage I update is based on a training fold, the resulting interim posterior is data-dependent. This is similar in spirit to training-sample, intrinsic, and fractional Bayes factor methods, where part of the likelihood information is used to turn an improper prior into a proper distribution. In the proposed framework, the Stage I posterior is not a prior specified independently of the observed data. Rather, Stage I updates the improper prior using a training fold and thereby regularizes it into a proper training posterior, which is then updated using the data in Stage II. The use of a $K$-fold structure reduces the dependence on any single arbitrary training subset, since the construction is repeated across different folds and the resulting candidates are compared using a validation criterion. Thus, the final inference is not based on one fixed training subset, but is guided by the predictive performance of the different fold-based updates. The stability of the resulting inference can then be examined by studying the effect of the number of folds $K$ and the variability across fold partitions, as illustrated in the simulation study below.

Because the Stage I distribution is constructed from part of the observed sample, the procedure also has an empirical-Bayes-like feature in the broad sense that the data contribute to the construction of a prior distribution used in a subsequent update (Robbins, 1956). It is not, however, conventional empirical Bayes in which an unknown prior distribution or its hyperparameters are estimated from a marginal sampling model and then substituted into the analysis. Here the original improper prior is fixed, and a designated training subset is used to convert it into a proper training posterior. For this reason, the proposed construction is more directly aligned with training-sample objective Bayes methods, while its data-dependent character should be kept explicit when interpreting the resulting evidence.

A key advantage of the proposed three-stage updating framework is that it enables the use of improper objective priors in inferential settings where a proper prior is required, such as hypothesis testing based on relative belief ratios (Evans, 2015), Bayes factors (Kass and Raftery, 1995), and Bayesian predictive or evidence measures that depend on normalized prior and posterior quantities (Gelman et al., 1996). In these settings, the inferential quantities themselves are not well defined under improper priors, even when the resulting posterior is proper. This substantially limits the practical use of improper priors in formal Bayesian inference. The proposed method addresses this limitation by using a training fold to obtain a proper interim posterior before the main inferential update.

Additionally, we examine the effect of the number of folds $K$ on the stability of the Stage I training posterior across several model settings. This analysis shows that increasing the number of folds reduces the amount of data available in each training fold, which can lead to unstable interim posterior estimates. Therefore, the number of folds must be chosen carefully to ensure that each training fold contains sufficient observations to produce a proper and stable Stage I posterior.

This paper is organized as follows. Section 2 presents the proposed three-stage Bayesian updating methodology, including the computational algorithm, its connections with training-sample and fractional Bayes methods, and illustrative examples. Section 3 applies the proposed framework to one-sample hypothesis testing for the normal mean when both the mean and variance are unknown, and reviews the relative belief ratio and strength of evidence. Section 4 evaluates the proposed procedure through a real-data example and a simulation study based on empirical RB power. Section 5 concludes with a discussion of practical implications and possible directions for future research. Section 6 contains the statements and declarations. Detailed mathematical derivations are provided in the Appendix.

The principal contribution of the proposed framework is therefore not the
training-sample regularization itself, but its organization within a
training--updating--validation construction in which a proper training
distribution is first obtained, subsequently updated for the main inference,
and assessed using held-out predictive information. This is particularly
useful for evidence measures, such as the relative belief ratio, that require
a proper reference distribution and therefore cannot be applied directly when
the original prior is improper. The $K$-fold formulation replaces reliance on
one prespecified training sample by a collection of fold-based candidate
constructions whose predictive behavior can be assessed in a transparent and
computationally manageable way.

\section{Methodology: Three-Stage Bayesian Updating Process}

As noted by Kass and Wasserman (1996), improper priors must be handled with caution, as they can lead to difficulties in posterior interpretation and inference. To address these challenges, we propose a three-stage Bayesian updating framework. The purpose of the framework is not to claim robustness in a general sense, but to construct a proper training posterior that can serve as the reference distribution for subsequent inferential quantities that are not defined under an improper prior. The proposed framework incorporates $K$-fold cross-validation to systematically compare fold-based constructions through held-out predictive performance.

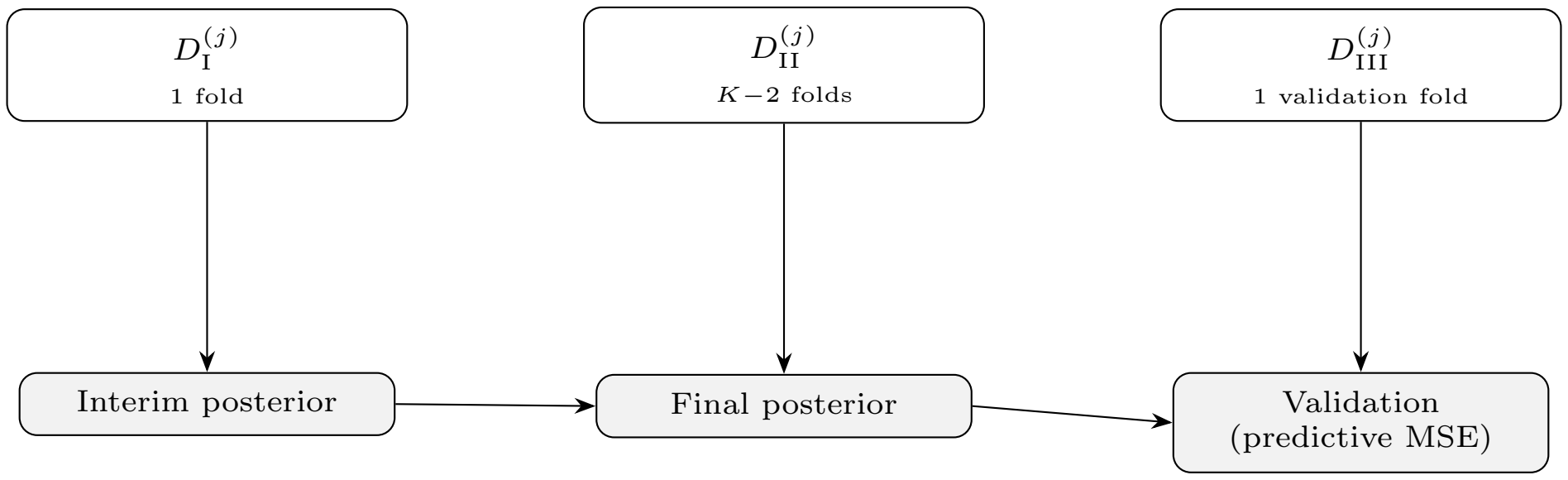
\begin{figure}[H]
\centering
\begin{tikzpicture}[
 node distance = 1.8cm and 1.6cm,
 every node/.style = {font=\scriptsize},
 box/.style = {draw, rounded corners, align=center, inner sep=4pt, minimum width=3.2cm},
 stage/.style = {draw, rounded corners, align=center, inner sep=4pt, fill=gray!10, minimum width=3.0cm}
]
\node[box] (DI) {$D_{\mathrm{I}}^{(j)}$\\ [2pt]\tiny 1 fold};
\node[box, right=1.4cm of DI] (DII) {$D_{\mathrm{II}}^{(j)}$\\ [2pt]\tiny $K{-}2$ folds};
\node[box, right=1.4cm of DII] (DIII) {$D_{\mathrm{III}}^{(j)}$\\ [2pt]\tiny 1 validation fold};
\node[stage, below=2.0cm of DI] (S1) {Interim posterior};
\node[stage, below=2.0cm of DII] (S2) {Final posterior};
\node[stage, below=2.0cm of DIII](S3) {Validation\\(predictive MSE)};
\draw[->, >=Stealth] (DI.south) -- (S1.north);
\draw[->, >=Stealth] (DII.south) -- (S2.north);
\draw[->, >=Stealth] (DIII.south)-- (S3.north);
\draw[->, >=Stealth] (S1.east) -- (S2.west);
\draw[->, >=Stealth] (S2.east) -- (S3.west);
\end{tikzpicture}
\caption{Schematic illustration of the three-stage Bayesian updating framework for construction $j$.}
\label{fig:three-stage}
\end{figure}

Figure~\ref{fig:three-stage} summarizes the three-stage construction. In this method, the dataset is randomly partitioned into $K$ equally (or nearly equally) sized folds, denoted as $D_1,D_2,\ldots,D_K$. For a fixed $K$-fold partition, there are $K(K-1)$ possible three-stage constructions, because any of the $K$ folds may be used in Stage I and, for each such choice, any of the remaining $K-1$ folds may be reserved for Stage III validation. We index these constructions by $j=1,\ldots,K(K-1)$. For construction $j$, let $D_{\mathrm{I}}^{(j)}$ denote the fold used in Stage I, let $D_{\mathrm{III}}^{(j)}$ denote the distinct fold reserved for Stage III validation, and let $D_{\mathrm{II}}^{(j)}$ denote the union of the remaining $K-2$ folds. Thus, each value of $j$ corresponds to one ordered assignment of distinct Stage-I and Stage-III folds.

Hence a fixed random $K$-fold partition produces $K(K-1)$ possible Stage I training-posterior/Stage II final-posterior constructions and $K(K-1)$ corresponding validation MSE values. This is much smaller than enumerating the combinatorially large collection of all possible partitions of the $n$ observations into $K$ folds. The proposed procedure does not search over that full combinatorial space; it first generates one random $K$-fold partition and then exhausts the $K(K-1)$ ordered Stage-I/Stage-III assignments within that partition. Equal or nearly equal fold sizes are used so that the amount of information assigned to the training and validation roles remains approximately comparable across configurations. Sensitivity to the initial random partition can be examined by repeating the complete procedure under additional random $K$-fold partitions. Throughout the paper, the superscript $(j)$ identifies one of the $K(K-1)$ possible constructions, while the subscripts I, II, and III identify the three stages of the procedure.

\noindent\textbf{Stage I} constructs an interim posterior by updating the improper prior $\pi(\theta)$ using data from $D_{\text{I}}^{(j)}$. The interim posterior distribution is
\begin{equation}
\label{interimpost}
  \pi^{(j)}(\theta \mid D_{\text{I}}^{(j)})
  \propto
  \pi(\theta)
  \prod_{y \in D_{\text{I}}^{(j)}} f(y \mid \theta),
\end{equation}
provided that the normalizing constant is finite. Thus, Stage I may be viewed as a training-posterior step. Its role is to use one fold of the data to transform the improper prior into a proper posterior distribution that can serve as the input for the subsequent update. The required fold size depends on the model; for example, one observation is sufficient in the normal model with known variance, whereas at least two observations are required when both the mean and variance are unknown.

\medskip
\noindent \textbf{Stage II} refines the interim posterior by updating it with data from the $K-2$ folds in $D_{\text{II}}^{(j)}$. The resulting posterior is
\begin{equation}
\pi^{\star(j)}(\theta\mid D_{\text{I}}^{(j)},D_{\text{II}}^{(j)})
\propto
\pi^{(j)}(\theta\mid D_{\text{I}}^{(j)})
\prod_{y\in D_{\text{II}}^{(j)}}f(y\mid\theta).
\label{stage-II-general}
\end{equation}
The conditioning in \eqref{stage-II-general} explicitly includes both $D_{\text{I}}^{(j)}$ and $D_{\text{II}}^{(j)}$, because the Stage II posterior is obtained by updating the Stage I training posterior.

\medskip
\noindent\textbf{Stage III} assesses predictive performance by using the final posterior from Stage II to construct a posterior predictive distribution and comparing its predictions with the held-out data in $D_{\text{III}}^{(j)}$. The posterior predictive distribution is
\begin{equation}
\pi(y_{\text{new}}\mid D_{\text{I}}^{(j)},D_{\text{II}}^{(j)})
=
\int \pi(y_{\text{new}}\mid\theta)
\pi^{\star(j)}(\theta\mid D_{\text{I}}^{(j)},D_{\text{II}}^{(j)})\,d\theta.
\label{pred-general}
\end{equation}
The predictive accuracy is assessed using
\begin{equation}
\text{MSE}^{(j)}
=
\frac{1}{n_{\text{III}}^{(j)}}
\sum_{y_i\in D_{\text{III}}^{(j)}}
\left(\hat y_i^{(j)}-y_i\right)^2,
\label{mse-general}
\end{equation}
where $\hat y_i^{(j)}$ is the posterior predictive mean.

The construction with the lowest MSE is identified as the best-performing construction among the $K(K-1)$ possibilities generated from the fixed $K$-fold partition. The MSE values and posterior summaries across all configurations can also be reported to assess stability. In applications where sensitivity to the initial random partition is a concern, the complete $K$-fold partitioning and $K(K-1)$-configuration evaluation can be repeated several times. This provides a practical way to examine the effect of the data-splitting mechanism without attempting an infeasible search over all possible partitions of the original observations.

The minimum MSE is used here as a selection criterion among the candidate constructions rather than as an unbiased estimate of overall predictive risk. Accordingly, it is useful to retain the complete set of validation MSE values and posterior summaries when assessing sensitivity to the fold assignment.

The role of the validation criterion should be distinguished from the subsequent inferential use of the selected training posterior. The minimum-MSE criterion is used to select, among the $K(K-1)$ candidate constructions indexed by $j$, the one having the best predictive performance on its corresponding held-out fold under squared-error loss. We do not claim that this selection criterion is optimal for the subsequent evidence measure. Rather, once a candidate is selected, its proper Stage I training posterior provides the reference distribution required for the Stage II evidence calculation, including the relative belief ratio considered below.

One could alternatively consider averaging candidate posteriors across folds. Such an approach, however, would define a different inferential procedure. In particular, relative belief evidence is defined through the change from a specified proper prior distribution to its corresponding posterior distribution. Averaging posterior distributions arising from different Stage I training posteriors would therefore also require specifying the appropriate reference distribution against which this change is to be measured. Our objective here is instead to retain a single, well-defined training-posterior-to-posterior update. Consequently, the resulting evidence should be interpreted as conditional on the data-driven fold-selection procedure. Accordingly, the procedure does not claim to provide selection-adjusted relative-belief evidence; the reported evidence is conditional on the selection mechanism described above. Alternative aggregation schemes for evidence across training splits are an interesting direction for future investigation, but they are outside the scope of the present framework.

\subsection{Pseudocode for Computational Algorithm}

Let $y=(y_1,\ldots,y_n)$ denote the observed data, partitioned into $K$ folds $\{D_1,\ldots,D_K\}$. The $K(K-1)$ possible ordered Stage-I/Stage-III assignments are indexed by a single construction index $j=1,\ldots,K(K-1)$. The algorithm enumerates these assignments, forms the corresponding Stage I and Stage II posteriors, and computes one validation MSE for each construction. The selected construction is the one having the minimum validation MSE. The pseudocode is displayed in Algorithm~\ref{three_stage}.

\begin{algorithm}[H]
\caption{Three-Stage Bayesian Updating with Cross-Validation}
\label{three_stage}
\begin{algorithmic}[1]
\Require Dataset $y$, number of folds $K\geq 3$
\Ensure Candidate posteriors, validation scores, and selected construction

\State Partition $y$ into $K$ folds $\{D_1,D_2,\ldots,D_K\}$
\State Initialize MSE\_list $\gets \emptyset$, Posteriors\_list $\gets \emptyset$
\State $j\gets 0$

\For{$a=1\to K$}
  \For{$b=1\to K$ such that $b\neq a$}
    \State $j\gets j+1$
    \State $D_{\text{I}}^{(j)}\gets D_a$
    \State $D_{\text{III}}^{(j)}\gets D_b$
    \State $D_{\text{II}}^{(j)}\gets \bigcup_{i\notin\{a,b\}}D_i$

    \State Compute $\pi^{(j)}(\theta\mid D_{\text{I}}^{(j)})$ using \eqref{interimpost}
    \State Compute $\pi^{\star(j)}(\theta\mid D_{\text{I}}^{(j)},D_{\text{II}}^{(j)})$ using \eqref{stage-II-general}

    \State Compute the posterior predictive mean $\hat y_{\text{new}}^{(j)}$ from \eqref{pred-general}
    \State Compute $\text{MSE}^{(j)}$ using \eqref{mse-general}

    \State Append $\text{MSE}^{(j)}$ to MSE\_list and $\pi^{\star(j)}$ to Posteriors\_list
  \EndFor
\EndFor

\State $j_{\text{best}}\gets \arg\min_{1\leq j\leq K(K-1)}\text{MSE}^{(j)}$
\State $\pi^*\gets \pi^{\star(j_{\text{best}})}$
\State Report $j_{\text{best}}$, $\pi^*$, and variation of summaries across the $K(K-1)$ constructions.
\State \Return $j_{\text{best}},\pi^*$

\end{algorithmic}
\end{algorithm}

\subsection{Connections with Training-Sample and Fractional Bayes Methods}

The Stage I construction is closely related to training-sample methods used in objective Bayesian model comparison. In intrinsic Bayes factor methodology, training samples are used to convert an improper prior into a proper distribution, and information is then combined across training samples to reduce dependence on a particular choice (Berger and Pericchi, 1996, 2004). The present framework uses the same general training-posterior principle, but its purpose is different: the proper Stage I distribution is subsequently updated and used as the reference distribution for relative-belief evidence, while Stage III supplies held-out predictive assessment of the fold-based constructions.

The proposed three-stage procedure is also related in spirit to the fractional Bayes factor approach of O'Hagan (1995), but the mechanism is different. In the fractional Bayes factor framework, a fraction $b\in(0,1)$ of the full likelihood is used to convert an improper prior into a proper data-dependent fractional prior, and the remaining likelihood contribution is then used for model comparison. Thus, O'Hagan's method does not require selecting a particular training subset or using a $K$-fold partition; instead, the full likelihood is raised to a fractional power. The fraction $b$ is commonly chosen to be large enough to make the resulting fractional prior proper, often corresponding to a minimal training fraction.

Let
$$
L_n(\theta)=\prod_{i=1}^n f(y_i\mid \theta)
$$
denote the full likelihood. In O'Hagan's fractional construction, a fraction $b\in(0,1)$ of the likelihood can be used to obtain the fractional prior
\begin{equation}
\pi_b(\theta\mid y)
=
\frac{L_n(\theta)^b\pi(\theta)}
{\int_\Theta L_n(\theta)^b\pi(\theta)\,d\theta},
\label{fractional-prior}
\end{equation}
provided that the normalizing constant is finite. The fractional prior in \eqref{fractional-prior} is obtained from the full likelihood raised to a fractional power, rather than from a selected training subset. The remaining likelihood contribution, proportional to $L_n(\theta)^{1-b}$, is then used for the subsequent model comparison step.

In contrast, the present paper uses an actual fold of the data to construct an interim posterior, which is then used as a training-posterior prior for the subsequent update. Specifically, the Stage I training posterior based on fold $D_{\text{I}}^{(j)}$ is
$$
\pi_{\text{I}}^{(j)}(\theta)
=
\frac{L_{\text{I}}^{(j)}(\theta)\pi(\theta)}
{\int_\Theta L_{\text{I}}^{(j)}(\theta)\pi(\theta)\,d\theta},
\qquad
L_{\text{I}}^{(j)}(\theta)=\prod_{y_i\in D_{\text{I}}^{(j)}} f(y_i\mid\theta).
$$
When the folds are of equal size, $|D_{\text{I}}^{(j)}|=n/K$, the Stage I update uses the same proportion of likelihood information as a fractional construction with training fraction $b=|D_{\text{I}}^{(j)}|/n=1/K$. The analogy is not that O'Hagan's method uses a $K$-fold partition, but rather that both approaches use part of the likelihood information to obtain a proper prior-like object from an improper prior. The proposed method differs by using actual data folds and by adding an explicit posterior predictive validation step to compare the resulting fold-based updates. The statistical consequence of choosing $K$, or equivalently choosing the training fraction $b=1/K$, is examined in Section~\ref{simulation}. Neither $b$ nor $K$ is completely free of a tuning choice. In the present construction, however, $K$ has the additional operational interpretation of determining both the Stage I training-fold size and the held-out validation-fold size. The lower bound on the training-fold size is dictated by posterior propriety, while the variance analysis and simulations in Section~\ref{simulation} examine the stability cost of making that fold too small. This provides a practical basis for using moderate values of $K$ rather than treating $K$ as an arbitrary tuning constant.

\subsection{Example: Normal Model with Known Variance}\label{Examples}

The proposed methodology is demonstrated using the normal model under Jeffreys' prior. The example follows the three-stage Bayesian updating framework, followed by validation using posterior predictive checks. We deliberately begin with a low-dimensional model in which all stages can be displayed analytically. This choice is intended to make the construction and its evidential use transparent rather than to suggest that prior elicitation is difficult in this example. Extensions to models with nuisance parameters and high-dimensional parameter spaces, where prior specification and training-sample choice can be substantially more consequential, are discussed as an important direction for future work.

\noindent Let $y_1,y_2,\ldots,y_n$ denote a random sample from $\mathcal{N}(\mu,\sigma^2)$, where $\mu\in\mathbb{R}$ and $\sigma^2$ is known. We consider Jeffreys' prior for $\mu$, given by $\pi(\mu)\propto 1$.

\medskip
\noindent \textbf{Stage I: Interim Posterior.} The improper prior $\pi(\mu)$ is updated using data from $D_{\text{I}}^{(j)}$. The likelihood function for this fold is
\begin{equation*}
f(D_{\text{I}}^{(j)}\mid \mu)
=
\prod_{y\in D_{\text{I}}^{(j)}}
\frac{1}{\sqrt{2\pi\sigma^2}}
\exp\left\{-\frac{(y-\mu)^2}{2\sigma^2}\right\}.
\end{equation*}
 Applying Bayes' theorem, the interim posterior is proportional to the likelihood, and hence
\begin{equation*}
\pi^{(j)}(\mu\mid D_{\text{I}}^{(j)})
\sim
\mathcal{N}\left(
\frac{\sum_{y\in D_{\text{I}}^{(j)}}y}{n_{\text{I}}^{(j)}},
\frac{\sigma^2}{n_{\text{I}}^{(j)}}
\right),
\end{equation*}
where $n_{\text{I}}^{(j)}$ is the number of observations in $D_{\text{I}}^{(j)}$.

\medskip
\noindent \textbf{Stage II: Final Posterior.} The interim posterior serves as the prior for the next update with data from $D_{\text{II}}^{(j)}$, which consists of the remaining $K-2$ folds. Updating the interim posterior with this new data, the final posterior distribution is
\begin{equation*}
\pi^{\star(j)}(\mu\mid D_{\text{I}}^{(j)},D_{\text{II}}^{(j)})
\sim
\mathcal{N}\left(
\frac{\sum_{y\in D_{\text{I}}^{(j)}\cup D_{\text{II}}^{(j)}}y}
{n_{\text{I}}^{(j)}+n_{\text{II}}^{(j)}},
\frac{\sigma^2}{n_{\text{I}}^{(j)}+n_{\text{II}}^{(j)}}
\right),
\end{equation*}
where $n_{\text{II}}^{(j)}$ is the number of observations in $D_{\text{II}}^{(j)}$. 

\medskip
\noindent \textbf{Stage III: Posterior Predictive and Validation.} In the final stage, the posterior predictive distribution is computed using the final posterior from Stage II and is evaluated on the held-out fold $D_{\text{III}}^{(j)}$. We have
\begin{equation*}
\pi(y_{\text{new}}\mid D_{\text{I}}^{(j)},D_{\text{II}}^{(j)})
=
\mathcal{N}\left(
\frac{\sum_{y\in D_{\text{I}}^{(j)}\cup D_{\text{II}}^{(j)}}y}
{n_{\text{I}}^{(j)}+n_{\text{II}}^{(j)}},
\sigma^2\left(1+\frac{1}{n_{\text{I}}^{(j)}+n_{\text{II}}^{(j)}}\right)
\right).
\end{equation*}
The mean of this distribution gives the predicted value $\hat{y}_{\text{new}}^{(j)}=\sum_{y\in D_{\text{I}}^{(j)}\cup D_{\text{II}}^{(j)}}y/(n_{\text{I}}^{(j)}+n_{\text{II}}^{(j)})$. To assess predictive accuracy, we compute the MSE in \eqref{mse-general}, which in this model reduces to
\begin{equation*}
\text{MSE}^{(j)}
=
\frac{1}{n_{\text{III}}^{(j)}}
\sum_{y\in D_{\text{III}}^{(j)}}
\left(y-\hat{y}_{\text{new}}^{(j)}\right)^2,
\end{equation*}
where $n_{\text{III}}^{(j)}$ is the number of observations in $D_{\text{III}}^{(j)}$. The model performance is evaluated across the $K(K-1)$ constructions, and the construction with the lowest MSE is selected.

For the normal model with known variance, the Stage I posterior is proper when $n_{\text{I}}^{(j)}\geq 1$. For the normal model with unknown variance, considered in Section~\ref{test}, the Stage I posterior is proper when $n_{\text{I}}^{(j)}\geq 2$ and the observations in the training fold are not all identical. Similar calculations can be done for other models such as Poisson and Exponential models.

\subsection{Trade-off between Fold Size and Interim Posterior Stability}\label{simulation}

Under standard regularity conditions and for large sample size $n$, the posterior distribution satisfies the usual asymptotic normal approximation
$$
p(\boldsymbol\theta\mid y_1,\ldots,y_n)
\xrightarrow{d}
\mathcal{N}_p\left(
\hat{\boldsymbol\theta},
I_n(\hat{\boldsymbol\theta})^{-1}
\right),
$$
where $\hat{\boldsymbol\theta}$ is the MLE of $\boldsymbol\theta$ and $I_n(\hat{\boldsymbol\theta})=nI_1(\hat{\boldsymbol\theta})$; see, for example, von Mises (1947) and van der Vaart (1998). Therefore,
$$
\operatorname{Var}(\boldsymbol\theta\mid \mathbf y)
\approx
\frac{1}{n}I_1(\hat{\boldsymbol\theta})^{-1}.
$$
Applying the same approximation to the interim posterior based on a subsample of size approximately $n/K$ gives
\begin{equation}
\operatorname{Var}(\boldsymbol\theta\mid D_{\text{I}}^{(j)})
\approx
\frac{K}{n}I_1(\hat{\boldsymbol\theta})^{-1}.
\label{varapprox}
\end{equation}
Using the fractional-training notation discussed in the previous subsection, this approximation can also be written as
$$
\operatorname{Var}(\boldsymbol\theta\mid D_{\text{I}}^{(j)})
\approx
\frac{1}{bn}I_1(\hat{\boldsymbol\theta})^{-1},
\qquad b=\frac{1}{K}.
$$
Thus, larger values of $K$, corresponding to smaller training fractions, produce more variable Stage I posteriors.

\begin{remark} 
 \begin{itemize}
  \item[(i)] The variance approximation in \eqref{varapprox} illustrates a direct relationship between the choice of the number of folds, $K$, and the stability of the interim posterior. For a fixed sample size $n$, increasing $K$ leads to higher interim posterior variance across folds. Therefore, when the sample size is small, selecting a large number of folds should be avoided.
  
  \item[(ii)] When the MLE is used to estimate $\boldsymbol{\theta}$, the fold size $n/K$ must be sufficient to ensure that the parameter can be estimated. For example, in the normal model with known variance, the posteriors described in Section~\ref{Examples} are proper only when the fold contains at least one observation. For the normal model with unknown variance, developed in Section~\ref{test} and in the Appendix, the posteriors are proper when the fold contains at least two observations and the training observations are not all identical; therefore, each fold must include a minimum of two non-identical data points. More generally, the minimum admissible fold size is model-dependent and should be chosen so that the Stage I posterior is proper.
 \end{itemize}
\end{remark}

Next, we conduct a simulation study to empirically examine the trade-off between the number of folds $K$ and the stability of posterior estimates. The goal of this simulation is to evaluate how Stage I posterior variability behaves as $K$ increases and to identify practical ranges of $K$ that provide stable inference. In this subsection only, the superscript $(j)$ indexes the $K$ possible choices of the Stage I fold, with $j=1,\ldots,K$, because the purpose here is to study the stability of the Stage I training posterior across folds rather than the full set of $K(K-1)$ three-stage constructions.

We consider the Normal model explained in Section~\ref{Examples} as well as two additional models: Poisson and Exponential. For all models, Jeffreys' prior is used. The derivations for Stages I, II, and III for the Poisson and Exponential models follow the same steps as the Normal model demonstrated in Section~\ref{Examples} and are therefore omitted. The simulated datasets are generated as follows:
\begin{itemize}
 \item \textbf{Normal Model:} $Y_i\sim\mathcal{N}(\mu_{\text{true}},\sigma^2_{\text{true}})$, with $\mu_{\text{true}}=5$ and $\sigma^2_{\text{true}}=2$.
 \item \textbf{Poisson Model:} $Y_i\sim\text{Poisson}(\lambda_{\text{true}})$, with $\lambda_{\text{true}}=5$.
 \item \textbf{Exponential Model:} $Y_i\sim\text{Exponential}(\lambda_{\text{true}})$, with rate $\lambda_{\text{true}}=5$.
\end{itemize}

Each dataset is divided into $K\in\{3,5,10,25\}$ folds, and the total sample sizes are $n\in\{50,100,500\}$. For each fold $j$, the Stage I posterior mean $\hat{\theta}^{(j)}$ is computed, and the empirical variance of these posterior means across folds is defined as
\begin{equation*}
\text{Empirical Variance}
=
\frac{1}{K}\sum_{j=1}^{K}
\left(\hat{\theta}^{(j)}-\bar{\theta}\right)^2,
\qquad
\bar{\theta}
=
\frac{1}{K}\sum_{j=1}^{K}\hat{\theta}^{(j)}.
\end{equation*}
For each combination of model, sample size, and number of folds, the reported empirical variance is computed from the Stage I posterior means obtained across the $K$ folds. This variance quantifies the stability of training-posterior estimates across different fold partitions. Table~\ref{table1} presents the empirical variance results.

\begin{table}[H]
\centering
\begin{tabular}{l|c|cccc}
\hline
\textbf{Model} & \textbf{$n$} & \textbf{$K=3$} & \textbf{$K=5$} & \textbf{$K=10$} & \textbf{$K=25$} \\
\hline
\multirow{3}{*}{Normal}
 & 50 & 0.0596 & 0.0989 & 0.1999 & 0.4989 \\
 & 100 & 0.0319 & 0.0516 & 0.0997 & 0.2506 \\
 & 500 & 0.0060 & 0.0101 & 0.0200 & 0.0504 \\
\hline
\multirow{3}{*}{Poisson}
 & 50 & 0.3051 & 0.4889 & 1.0051 & 2.5203 \\
 & 100 & 0.1505 & 0.2500 & 0.4970 & 1.2447 \\
 & 500 & 0.0309 & 0.0513 & 0.1018 & 0.2478 \\
\hline
\multirow{3}{*}{Exponential}
 & 50 & 1.7338 & 4.0075 & 14.6328 & 500.6985 \\
 & 100 & 0.8990 & 1.5697 & 3.8741 & 23.1803 \\
 & 500 & 0.1450 & 0.2606 & 0.5440 & 1.5625 \\
\hline
\end{tabular}
\caption{Empirical variance of Stage I posterior means across different sample sizes $n$ and folds $K$.}
\label{table1}
\end{table}

The results in Table~\ref{table1} reveal a clear pattern that is consistent with the theoretical discussion. For fixed $n$, the empirical variance of posterior means tends to increase as $K$ becomes larger, reflecting the growing instability caused by smaller fold sizes. The effect is most pronounced for the Exponential model, where the behavior of Jeffreys' prior combined with the small sample size per fold produces highly variable posterior estimates. In contrast, the Normal and Poisson models display a slower rate of increase, suggesting more stable updating for moderate values of $K$.

In general, several key observations emerge:
\begin{itemize}
 \item For moderate values of $K$, such as $K=5$ or $K=10$, posterior variability remains relatively stable, particularly when $n\geq 100$.
 \item When $K$ becomes very large relative to $n$, posterior estimates exhibit strong dispersion across folds, especially under the Exponential model.
 \item Increasing $K$ enhances the cross-validation aspect of the method but simultaneously reduces $n_{\text{I}}^{(j)}$ and weakens interim posterior stability.
\end{itemize}

In the models considered here, moderate fold numbers such as $K=5$ or $K=10$ when $n\geq 100$ provide a reasonable balance between model validation and posterior stability. For the smaller datasets considered here $(n<100)$, values such as $K=3$ or $K=5$ help ensure that each fold contains enough data to produce proper and stable posterior distributions.

\section{Application to Hypothesis Testing: Bayesian One-Sample \textit{t}-Test}
\label{test}

The proposed framework in this paper is considerably more general and can be applied to a wide range of inferential statistical problems, including hypothesis testing. For illustration, we apply the three-stage Bayesian updating framework to the problem of one-sample hypothesis testing in the normal model. Specifically, we assess the plausibility of a hypothesized population mean using the relative belief ratio and the associated strength of evidence. These two quantities, introduced by Evans (2015), provide a coherent and interpretable alternative to classical testing procedures. While Abdelrazeq et al. (2020) developed a one-sample Bayesian test for the mean based on the relative belief ratio using informative priors, their approach requires prior elicitation. In contrast, the current work employs improper objective priors and uses the proposed three-stage updating procedure to construct a proper training posterior before carrying out the final inferential update.

Let $y=(y_1,y_2,\dots,y_n)$ be a random sample from a normal distribution $N(\mu,\sigma^2)$, where both $\mu$ and $\sigma^2$ are unknown. The testing objective is to assess the point null hypothesis
$$
H_0:\mu=\mu_0,
$$
for a fixed value $\mu_0\in\mathbb{R}$.

\noindent In the frequentist paradigm, when $\sigma^2$ is unknown, inference is based on the $t$-statistic. The two-sided $p$-value is calculated as $2P(T>|t|)$, where $T$ follows a $t$-distribution with $n-1$ degrees of freedom. The null hypothesis is rejected at level $\alpha$ if $|t|>t_{n-1,\alpha/2}$. As a Bayesian alternative, we adopt Jeffreys' improper prior
$$
\pi(\mu,\sigma^2)\propto \frac{1}{\sigma^2}
$$
and apply the three-stage Bayesian updating procedure to obtain a proper training posterior and a subsequent final posterior. The relative belief ratio quantifies how belief in the hypothesized value changes after observing the data, while the strength of evidence provides a calibrated measure of support based on the posterior distribution.

The relative belief ratio is a fundamental Bayesian tool for measuring the evidence in favor of a hypothesized value. Given a prior distribution $\pi(\theta)$ on the parameter space $\Theta$ and a posterior distribution $\pi(\theta\mid y)$ after observing data $y$, the relative belief ratio at $\theta_0$ is defined as
\begin{equation}
RB(\theta_0\mid y)=\frac{\pi(\theta_0\mid y)}{\pi(\theta_0)},
\label{RB-def}
\end{equation}
provided both prior and posterior densities are continuous and proper at $\theta_0$. This ratio quantifies how belief in $\theta_0$ has changed due to the data. If $RB(\theta_0\mid y)>1$, there is evidence in favor of $\theta_0$; if $RB(\theta_0\mid y)<1$, there is evidence against it; and if $RB(\theta_0\mid y)=1$, the data have not changed belief in $\theta_0$. When the prior is improper, \eqref{RB-def} is not directly defined. In the proposed framework, the Stage I posterior is used as a proper training posterior, which then allows the relative belief ratio to be computed after the Stage II update.

For point-null problems, the posterior-to-prior density ratio is also closely related to the Savage--Dickey representation of a Bayes factor under the usual compatibility conditions on the nuisance-parameter priors; see Verdinelli and Wasserman (1995). This connection is useful for interpreting the density ratio, while the relative-belief approach additionally reports the associated strength of evidence through the posterior distribution of relative-belief values.

While the relative belief ratio provides a pointwise measure of evidence at $\theta_0$, the strength of evidence contextualizes this value within the posterior distribution. As defined by Evans (2015), the strength is given by
$$
\text{Strength}(\theta_0\mid y)
=
\Pi\left(RB(\theta\mid y)\leq RB(\theta_0\mid y)\mid y\right)
=
\int_{\{\theta: RB(\theta\mid y)\leq RB(\theta_0\mid y)\}}\pi(\theta\mid y)\,d\theta,
$$
where $\Pi(\cdot\mid y)$ denotes posterior probability. If $RB(\theta_0\mid y)<1$, a small value of the strength indicates strong evidence against $\theta_0$, since most posterior values have larger relative belief ratios than $\theta_0$. Conversely, if $RB(\theta_0\mid y)>1$, a large strength value indicates strong evidence in favor of $\theta_0$. Together, the relative belief ratio and its strength provide a coherent Bayesian framework for hypothesis testing.

We now formally describe the proposed testing procedure. We use the Inverse-Gamma parameterization with density
\begin{equation}
p(x)=\frac{\beta^\alpha}{\Gamma(\alpha)}x^{-\alpha-1}\exp\left(-\frac{\beta}{x}\right),
\qquad x>0. 
\label{IG} 
\end{equation}
For the interim posterior, using the improper prior with $D_{\text{I}}^{(j)}$, we obtain
\begin{equation}
\mu\mid \sigma^2,D_{\text{I}}^{(j)}
\sim
N\left(\mu_{\text{I}}^{(j)}, \lambda_{\text{I}}^{2(j)}\sigma^2\right),
\qquad
\sigma^2\mid D_{\text{I}}^{(j)}
\sim
\IG\left(\alpha_{\text{I}}^{(j)},\beta_{\text{I}}^{(j)}\right),
\label{prior}
\end{equation}
where
\begin{equation}
\mu_{\text{I}}^{(j)}=\bar y_{\text{I}}^{(j)},\qquad
\lambda_{\text{I}}^{2(j)}=\frac{1}{n_{\text{I}}^{(j)}},\qquad
\alpha_{\text{I}}^{(j)}=\frac{n_{\text{I}}^{(j)}-1}{2},\qquad
\beta_{\text{I}}^{(j)}=\frac{(n_{\text{I}}^{(j)}-1)S_{\text{I}}^{2(j)}}{2}.
\label{stage-I-hyp}
\end{equation}
Here
$$
\bar y_{\text{I}}^{(j)}
=
\frac{1}{n_{\text{I}}^{(j)}}\sum_{y\in D_{\text{I}}^{(j)}}y,
\qquad
S_{\text{I}}^{2(j)}
=
\frac{1}{n_{\text{I}}^{(j)}-1}
\sum_{y\in D_{\text{I}}^{(j)}}(y-\bar y_{\text{I}}^{(j)})^2.
$$

Updating the interim posterior with $D_{\text{II}}^{(j)}$ gives
\begin{equation}
\mu\mid \sigma^2,D_{\text{I}}^{(j)},D_{\text{II}}^{(j)}
\sim
N\left(\mu_{\text{II}}^{(j)}, \lambda_{\text{II}}^{2(j)}\sigma^2\right),
\qquad
\sigma^2\mid D_{\text{I}}^{(j)},D_{\text{II}}^{(j)}
\sim
\IG\left(\alpha_{\text{II}}^{(j)},\beta_{\text{II}}^{(j)}\right),
\label{post}
\end{equation}
where
$$
\mu_{\text{II}}^{(j)}
=
\frac{
 n_{\text{I}}^{(j)}\bar y_{\text{I}}^{(j)}
 +
 n_{\text{II}}^{(j)}\bar y_{\text{II}}^{(j)}
}
{n_{\text{I}}^{(j)}+n_{\text{II}}^{(j)}},
\qquad
\lambda_{\text{II}}^{2(j)}
=
\frac{1}{n_{\text{I}}^{(j)}+n_{\text{II}}^{(j)}}.
$$
The remaining posterior parameters are
\begin{equation}
\alpha_{\text{II}}^{(j)}
=
\frac{n_{\text{I}}^{(j)}+n_{\text{II}}^{(j)}-1}{2},
\label{alpha-II}
\end{equation}
and
\begin{equation}
\beta_{\text{II}}^{(j)}
=
\frac{(n_{\text{I}}^{(j)}-1)S_{\text{I}}^{2(j)}}{2}
+
\frac{(n_{\text{II}}^{(j)}-1)S_{\text{II}}^{2(j)}}{2}
+
\frac{n_{\text{I}}^{(j)}n_{\text{II}}^{(j)}}{2(n_{\text{I}}^{(j)}+n_{\text{II}}^{(j)})}
\left(\bar y_{\text{I}}^{(j)}-\bar y_{\text{II}}^{(j)}\right)^2,
\label{beta-II}
\end{equation}
where $S_{\text{II}}^{2(j)}=(n_{\text{II}}^{(j)}-1)^{-1}\sum_{y\in D_{\text{II}}^{(j)}}(y-\bar y_{\text{II}}^{(j)})^2$.

The posterior predictive distribution for a new observation is
\begin{equation*}
Y_{\text{new}}\mid D_{\text{I}}^{(j)},D_{\text{II}}^{(j)}
\sim
t_{2\alpha_{\text{II}}^{(j)}}\left(
\mu_{\text{II}}^{(j)},
\sqrt{
\frac{\beta_{\text{II}}^{(j)}}{\alpha_{\text{II}}^{(j)}}
\left(1+\lambda_{\text{II}}^{2(j)}\right)}
\right),
\end{equation*}
where $t_{r}(0,1)$ denotes the $t$ distribution with $r$ degrees of freedom and $t_{r}(\mu,\sigma)=\mu+\sigma t_{r}(0,1)$. Thus, the predicted value is $\hat y_{\text{new}}^{(j)}=\mu_{\text{II}}^{(j)}$. The MSE for the posterior predictive distribution is computed as
\begin{equation}
\text{MSE}^{(j)}
=
\frac{1}{n_{\text{III}}^{(j)}}
\sum_{y\in D_{\text{III}}^{(j)}}
\left(y-\hat y_{\text{new}}^{(j)}\right)^2,
\label{mse}
\end{equation}
where $n_{\text{III}}^{(j)}$ is the number of observations in $D_{\text{III}}^{(j)}$.

After identifying the best-performing construction by the index $j=j_{\text{best}}$, as described in Algorithm~\ref{three_stage}, we omit the explicit dependence on $j_{\text{best}}$ in what follows. For example, we write $D_{\text{I}}$ to represent $D_{\text{I}}^{(j_{\text{best}})}$, with the understanding that all quantities are based on the selected construction $j=j_{\text{best}}$.  Note that the complete derivation of the three-stage procedure is provided in the Appendix. 

Because $\sigma^2$ is unknown, the relative belief ratio for $\mu_0$ must be computed from the marginal prior and posterior densities of $\mu$, not from conditional normal densities given a sampled value of $\sigma^2$. This follows from the definition in \eqref{RB-def}, which is expressed in terms of the prior and posterior densities of the parameter of interest. Under the Normal-Inverse-Gamma form in \eqref{prior} and \eqref{post}, integrating out $\sigma^2$ gives marginal Student-$t$ distributions for $\mu$; this is the standard marginal form of the normal-inverse-gamma conjugate analysis (see, for example, Murphy, 2007). The detailed derivation is also provided in the Appendix. The Stage I marginal prior distribution of $\mu$ is
\begin{equation*}
\mu\mid D_{\text{I}}
\sim
t_{2\alpha_{\text{I}}}
\left(
\mu_{\text{I}},
\sqrt{\frac{\beta_{\text{I}}}{\alpha_{\text{I}}}\lambda_{\text{I}}^2}
\right),
\end{equation*}
and the Stage II marginal posterior distribution of $\mu$ is
\begin{equation*}
\mu\mid D_{\text{I}},D_{\text{II}}
\sim
t_{2\alpha_{\text{II}}}
\left(
\mu_{\text{II}},
\sqrt{\frac{\beta_{\text{II}}}{\alpha_{\text{II}}}\lambda_{\text{II}}^2}
\right).
\end{equation*}
Therefore, the relative belief ratio for testing $H_0:\mu=\mu_0$ is
\begin{equation}
RB(\mu_0\mid D_{\text{II}})
=
\frac{
t_{2\alpha_{\text{II}}}\left(
\mu_0;\mu_{\text{II}},
\sqrt{\dfrac{\beta_{\text{II}}}{\alpha_{\text{II}}}\lambda_{\text{II}}^2}
\right)
}
{
t_{2\alpha_{\text{I}}}\left(
\mu_0;\mu_{\text{I}},
\sqrt{\dfrac{\beta_{\text{I}}}{\alpha_{\text{I}}}\lambda_{\text{I}}^2}
\right)
},
\label{RB-marginal}
\end{equation}
where $t_\nu(x;m,s)$ denotes the density of a Student-$t$ distribution with degrees of freedom $\nu$, location $m$, and scale $s$, evaluated at $x$. 

For a generic value $\mu$, $RB(\mu\mid D_{\text{II}})$ is obtained from \eqref{RB-marginal} by replacing $\mu_0$ with $\mu$. The strength of evidence is then computed as
\begin{equation}
\text{Strength}(\mu_0\mid D_{\text{II}})
=
P_{\mu\mid D_{\text{I}},D_{\text{II}}}
\left\{
RB(\mu\mid D_{\text{II}})
\leq
RB(\mu_0\mid D_{\text{II}})
\right\}.
\label{strength-marginal}
\end{equation}
In practice, this probability is easily evaluated by Monte Carlo sampling from the marginal posterior Student-$t$ distribution of $\mu$. Specifically, one draws $\mu^{(1)},\ldots,\mu^{(M)}$ from the Stage II marginal posterior distribution of $\mu$ and estimates the strength by
\begin{equation*}
\widehat{\text{Strength}}(\mu_0\mid D_{\text{II}})
=
\frac{1}{M}
\sum_{r=1}^{M}
\mathbf{1}
\left[
RB(\mu^{(r)}\mid D_{\text{II}})
\leq
RB(\mu_0\mid D_{\text{II}})
\right].
\end{equation*}
This marginal-density version avoids replacing a ratio of marginal densities by an expectation of conditional density ratios and is consistent with the definition of relative belief in \eqref{RB-def}.

\section{Performance Evaluation}
\subsection{Real-Life Example}\label{examples}

In this subsection, we examine an example related to doctor visits, adapted from Bluman (2009). According to a Gallup Poll, the average number of annual physician visits for women is 5.8. A researcher randomly selected 20 women and recorded the following data on their annual visits: 3, 2, 1, 3, 7, 2, 9, 4, 6, 6, 8, 0, 5, 6, 4, 2, 1, 3, 4, 1. We aim to test $H_0:\mu=\mu_0$, where $\mu$ represents the true average number of visits per year. We consider two values of $\mu_0$, namely 5.8 and 3.8.

Using the proposed approach with $K=5$ and \texttt{set.seed(10)}, the selected subsets are $D_{\text{I}}=\{7,9,3,1\}$, $D_{\text{II}}=\{3,2,8,0,4,6,6,6,1,2,1,4\}$, and $D_{\text{III}}=\{3,5,4,2\}$. The corresponding statistics are $n_{\text{I}}=4$, $n_{\text{II}}=12$, $n_{\text{III}}=4$, $\bar y_{\text{I}}=5$, $S_{\text{I}}^2=13.33$, $\bar y_{\text{II}}=3.58$, and $S_{\text{II}}^2=6.27$.

Applying the formulas in \eqref{stage-I-hyp}, \eqref{alpha-II}, and \eqref{beta-II}, the Stage I hyperparameters are $\mu_{\text{I}}=5$, $\lambda_{\text{I}}^2=0.25$, $\alpha_{\text{I}}=1.5$, and $\beta_{\text{I}}=20$. The Stage II posterior hyperparameters are $\mu_{\text{II}}=3.9375$, $\lambda_{\text{II}}^2=0.0625$, $\alpha_{\text{II}}=7.5$, and $\beta_{\text{II}}=57.46875$. The predicted value is $\hat y_{\text{new}}=3.9375$, and the minimum MSE, computed using \eqref{mse}, is 1.4414.

Using the relative belief ratio in \eqref{RB-marginal}, when $\mu_0=5.8$, we obtain $RB(5.8\mid D_{\text{II}})=0.1364$ and $\operatorname{Strength}(5.8\mid D_{\text{II}})=0.0119$, where the strength is evaluated using \eqref{strength-marginal} by Monte Carlo sampling from the marginal posterior Student-$t$ distribution of $\mu$. Since the relative belief ratio is less than 1 and the strength is small, these values indicate strong evidence against $H_0:\mu=5.8$.

For comparison, we compute the Bayes factor (BF) as described by Morey et al. (2022) and the classical $p$-value using a two-sided $t$-test. The BF was calculated using the \texttt{R} package \texttt{BayesFactor}, following Rouder et al. (2009). We interpret the BF according to the scale of Jeffreys (1961), as refined by Kass and Raftery (1995): if $BF=1$, there is no evidence; if $1<BF<3$, the evidence is anecdotal; if $3<BF\leq 10$, the evidence is moderate; if $10<BF\leq 30$, the evidence is strong; if $30<BF\leq 100$, the evidence is very strong; and if $BF>100$, the evidence is extreme against $H_0$. Conversely, if $BF<1$, then $1/BF$ may be used to describe the evidence in favor of $H_0$.

Using the full dataset with $n=20$ and testing $\mu_0=5.8$, the Bayes factor is $BF=15.9634$, suggesting strong evidence against $H_0$. The two-sided classical $p$-value is 0.0026, leading to rejection of $H_0$ at the 5\% significance level.

When $\mu_0=3.8$, the relative belief ratio and strength are
$$
RB(3.8\mid D_{\text{II}})=3.6090,
\qquad
\operatorname{Strength}(3.8\mid D_{\text{II}})=0.9386.
$$
Since the relative belief ratio is greater than 1 and the strength is large, these values indicate strong evidence in favor of $H_0:\mu=3.8$. The Bayes factor is $BF=0.2332$, again suggesting evidence in favor of $H_0$, and the two-sided classical $p$-value is 0.9302, leading us not to reject $H_0$.

In both cases, the proposed approach provides coherent and interpretable conclusions that agree with the Bayes factor and classical $t$-test comparisons. This example is intended as an illustration of the proposed updating and evidence calculations. Since the observations are counts and the sample size is small, a count model could also be considered in practice.

\subsection{Simulation Study}

In this subsection, a simulation study is conducted to evaluate the operating behavior of the proposed relative belief ratio procedure across varying sample sizes. For each true value of $\mu$, we estimate the empirical RB power, defined as the proportion of replications in which the procedure provides evidence against the null hypothesis $H_0:\mu=\mu_0$, that is, the proportion of replications for which $RB(\mu_0\mid D_{\text{II}})<1$. This use of the term power is analogous to classical power, but it is not tied to a pre-specified frequentist significance level $\alpha$. We simulate data from the normal model $y_i\sim N(\mu,\sigma^2)$, where the true variance is fixed at $\sigma^2=1$, but inference is carried out under the unknown-variance framework described in Section~\ref{test}. The null value is fixed at $\mu_0=0$, and the true mean is varied over $\mu\in\{-1.0,-0.9,\ldots,0.9,1.0\}$. For each value of $\mu$ and each sample size $n\in\{20,50,100,500\}$, we perform 1,000 independent replications.

In each replication, the proposed three-stage procedure is applied with $K=5$ folds. All $K(K-1)$ possible constructions are evaluated. For each construction, one fold is used in Stage I, a distinct fold is reserved for Stage III validation, and the remaining $K-2$ folds are used in Stage II. The construction with the minimum validation MSE is then selected. The relative belief ratio is then computed using the marginal-density formula in \eqref{RB-marginal}. For each value of $\mu$, the empirical RB power is computed as the proportion of the 1,000 replications for which $RB(\mu_0\mid D_{\text{II}})<1$.

We do not compare this empirical RB power with the rejection probability of a classical $t$-test or with Bayes factor decisions in this simulation study. Such comparisons are not directly calibrated, since these methods use different inferential frameworks, different prior structures or calibration rules, and, in the case of the classical test, a pre-specified significance level $\alpha$. Therefore, the simulation is focused only on the operating behavior of the proposed relative belief procedure.

\begin{figure}[H]
\centering
\IfFileExists{new2.pdf}
{\includegraphics[width=0.8\textwidth]{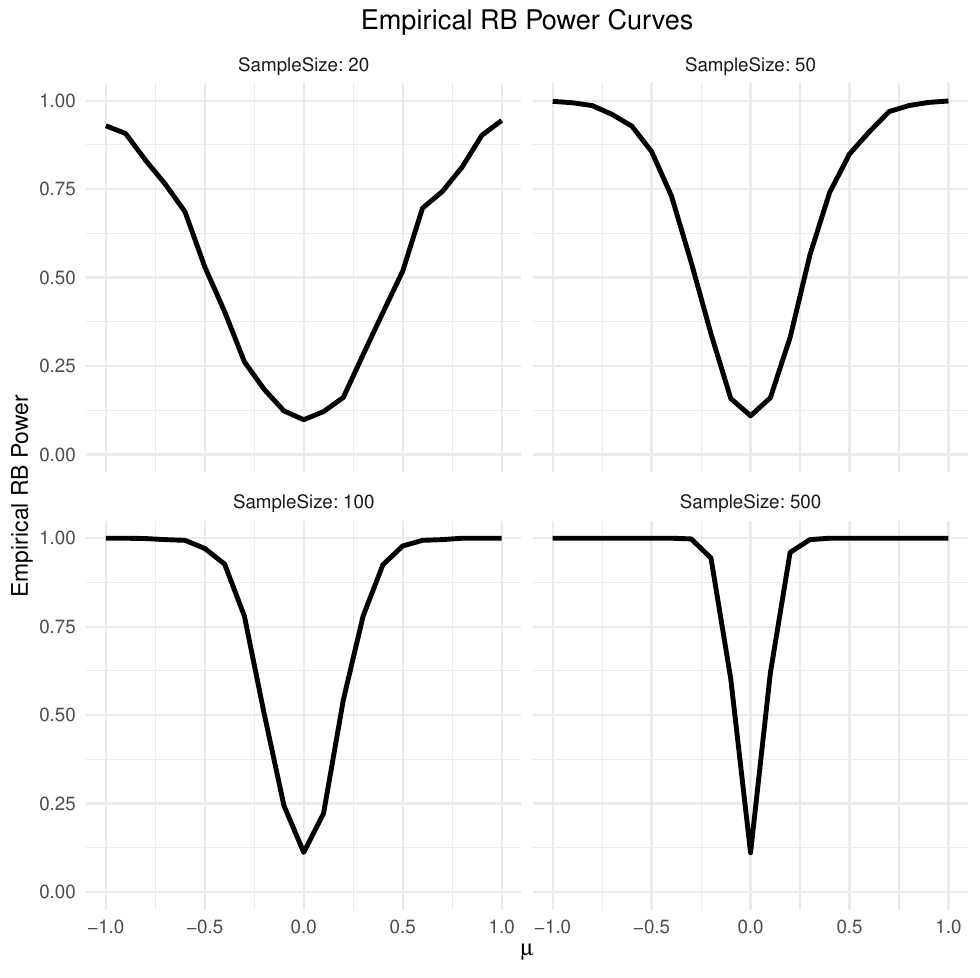}}
{\fbox{\parbox{0.75\textwidth}{\centering RB power curve to be inserted here.}}}
\caption{Empirical RB power curves based on the relative belief ratio. The plotted quantity is the empirical proportion of replications for which $RB(\mu_0\mid D_{\text{II}})<1$ as a function of the true mean $\mu$, for different sample sizes.}
\label{rb-power-curves}
\end{figure}

Figure~\ref{rb-power-curves} shows that the empirical RB power is approximately symmetric around the null value $\mu_0=0$ and increases as the true mean moves farther away from zero. The curves also become steeper as the sample size increases, indicating that the proposed RB procedure becomes more sensitive to departures from the null as more data become available.

Table~\ref{rb-power} reports the empirical RB power for selected positive values of $\mu$ and $n$. The table also reports the Monte Carlo standard error (MCSE), computed as $\sqrt{\hat p(1-\hat p)/1000}$, where $\hat p$ denotes the empirical RB power based on the 1,000 replications.

\begin{table}[H]
\centering
\begin{tabular}{cccc}
\toprule
\textbf{Sample Size} & \textbf{True $\mu$} & \textbf{Empirical  RB Power} & \textbf{MCSE} \\
\midrule
20 & 0.2 & 0.161 & 0.0116 \\
20 & 0.4 & 0.401 & 0.0155 \\
20 & 0.6 & 0.696 & 0.0145 \\
20 & 0.8 & 0.812 & 0.0124 \\
20 & 1.0 & 0.944 & 0.0073 \\
\midrule
50 & 0.2 & 0.331 & 0.0149 \\
50 & 0.4 & 0.741 & 0.0139 \\
50 & 0.6 & 0.912 & 0.0090 \\
50 & 0.8 & 0.986 & 0.0037 \\
50 & 1.0 & 0.999 & 0.0010 \\
\midrule
100 & 0.2 & 0.543 & 0.0158 \\
100 & 0.4 & 0.925 & 0.0083 \\
100 & 0.6 & 0.994 & 0.0024 \\
100 & 0.8 & 1.000 & 0.0000 \\
100 & 1.0 & 1.000 & 0.0000 \\
\midrule
500 & 0.2 & 0.960 & 0.0062 \\
500 & 0.4 & 1.000 & 0.0000 \\
500 & 0.6 & 1.000 & 0.0000 \\
500 & 0.8 & 1.000 & 0.0000 \\
500 & 1.0 & 1.000 & 0.0000 \\
\bottomrule
\end{tabular}
\caption{Empirical RB power of the proposed relative belief procedure for selected positive values of the true mean $\mu$. The RB power is the empirical proportion of replications for which $RB(\mu_0\mid D_{\text{II}})<1$. MCSE denotes the Monte Carlo standard error of this empirical proportion.}
\label{rb-power}
\end{table}

The results in Table~\ref{rb-power} show that the empirical RB power increases as the true mean moves away from the null value $\mu_0=0$. For example, when $n=20$, the RB power increases from 0.161 at $\mu=0.2$ to 0.944 at $\mu=1.0$. When $n=50$, the RB power increases from 0.331 at $\mu=0.2$ to 0.999 at $\mu=1.0$. For $n=100$, the RB power is already 0.925 at $\mu=0.4$, and for $n=500$, even a moderate deviation such as $\mu=0.2$ produces evidence against the null in 96.0\% of the replications.

The full simulation also includes the null case $\mu=0$. The empirical proportions under the null were approximately 0.098, 0.109, 0.112, and 0.111 for $n=20,50,100$, and 500, respectively. Under the null, these values are not powers; they are empirical false-evidence frequencies for the rule $RB(\mu_0\mid D_{\text{II}})<1$ under this simulation design. We report them separately because the relative-belief rule is evidential rather than calibrated to a pre-specified frequentist significance level.

Overall, the simulation results show that the proposed three-stage relative belief procedure is sensitive to departures from the null value and becomes increasingly decisive as the sample size grows. Equivalently, the empirical RB power increases as the true mean moves farther from the hypothesized value. The study also illustrates how the marginal-density version of the relative belief ratio can be implemented in repeated sampling experiments under the unknown-variance normal model.
\section{Conclusion}

The three-stage Bayesian updating framework developed in this paper provides a systematic way to carry out Bayesian inference when the analysis begins with an improper prior. The main purpose of the framework is not simply to obtain a posterior distribution, but to address inferential settings in which a proper prior is required before meaningful evidence measures can be defined. Such settings arise in hypothesis testing based on relative belief ratios, posterior predictive assessment, and other Bayesian measures that depend on normalized prior, posterior, or predictive quantities. Since these quantities are not directly defined under improper priors, the proposed procedure uses an initial training fold to construct a proper interim posterior before carrying out the main inferential update.

The proposed method should be interpreted as a data-dependent training-posterior approach rather than as a fully prior-independent regularization of an improper prior. This distinction is important because part of the observed data is used to construct the interim posterior. Consequently, the resulting evidence measures should be interpreted conditionally on the data-splitting rule. At the same time, the use of a $K$-fold structure reduces the dependence on a single arbitrary training subset by repeating the construction across folds and selecting the final posterior through posterior predictive validation. For this reason, sensitivity to $K$, random partitioning, and the validation criterion should be examined in applications.

The connections with intrinsic training-sample methods and O'Hagan's fractional training idea provide useful context for the role of Stage I and the choice of $K$. In the proposed fold-based construction, the Stage I update uses approximately a fraction $1/K$ of the data, which is analogous to using a fractional training likelihood with $b=1/K$. The variance approximation shows that increasing $K$ increases the variability of the Stage I posterior because the training fold becomes smaller. The simulation results for the Normal, Poisson, and Exponential models illustrate this trade-off and suggest that moderate values of $K$, such as $K=5$ or $K=10$, can provide a reasonable balance between posterior stability and predictive validation.

The framework was also applied to one-sample hypothesis testing for the normal mean when both $\mu$ and $\sigma^2$ are unknown. In this setting, the relative belief ratio and the associated strength of evidence provide interpretable Bayesian measures of evidence for or against the hypothesized mean. A key point in the unknown-variance case is that the relative belief ratio for $\mu_0$ must be computed as a ratio of marginal densities of $\mu$, not as an average of conditional normal density ratios. Accordingly, the paper uses the marginal Student-$t$ distributions induced by the Stage I and Stage II Normal-Inverse-Gamma distributions.

The real-data example illustrates the practical implementation of the proposed method and the interpretation of the relative belief ratio and strength. The simulation study further examines the repeated-sampling behavior of the procedure through the empirical RB power. The results show that the empirical RB power increases as the true mean moves away from the null value and as the sample size increases, indicating that the procedure becomes more sensitive to departures from the hypothesized value.

Future research will extend the proposed framework to more complex
multivariate evidence problems. In particular, we plan to develop relative
belief implementations for Hotelling's $T^2$ problem and multivariate analysis
of variance (MANOVA). These applications are especially relevant because the
presence of multivariate parameters and nuisance covariance structures makes
the specification of suitable proper prior distributions more challenging,
while relative belief evidence assessment requires a proper reference
distribution. The proposed training-posterior construction provides a natural
mechanism for obtaining such a reference distribution before the main
inferential update. These extensions will also provide an opportunity to study
the framework in higher-dimensional settings where direct prior elicitation
and the choice of a training sample can be substantially more consequential.
Other directions include hierarchical models and generalized linear models,
the use of weakly informative priors when the training sample is small or
unstable, validation criteria beyond MSE, and repeated splitting or alternative
aggregation schemes for evidence across training splits.

Overall, the proposed three-stage framework broadens the range of settings
in which evidence-based Bayesian inference can be carried out with objective
improper priors. Its contribution lies in combining a proper training-posterior
construction, Bayesian updating, and held-out predictive validation within a
single $K$-fold framework, thereby supplying the proper reference distribution
needed for relative belief evidence assessment. The one-sample problem studied
here provides a transparent illustration of the construction, while the
planned multivariate extensions, including Hotelling's $T^2$ and MANOVA,
highlight its potential usefulness in problems involving nuisance covariance
structures and more difficult prior specification.

\section{Statements and Declarations}

\noindent \textbf{Conflict of Interest:} On behalf of all authors, the corresponding author states that there is no conflict of interest.

\noindent \textbf{Competing Interests:} The authors declare that they have no known financial or non-financial competing interests that could have appeared to influence the work reported in this paper.


\noindent \textbf{Funding:} This research was supported by the Faculty Research Grant at the American University of Sharjah under grant number FRG24-C-S02.

\noindent \textbf{Data Availability:} No new data were created in this study.
 

\appendix

\section{Mathematical Derivations for the Three-Stage Updating Procedure and the Strength Formula}

Let $y_1,\ldots,y_n$ be i.i.d. from the normal model $N(\mu,\sigma^2)$, where both $\mu$ and $\sigma^2$ are unknown. We consider Jeffreys' improper prior
$$
\pi(\mu,\sigma^2)\propto \frac{1}{\sigma^2}.
$$
Throughout this appendix, the inverse-gamma distribution is parameterized by the density in \eqref{IG}.

\subsection*{Stage I: Interim Posterior Based on $D_{\text{I}}^{(j)}$}

Let $D_{\text{I}}^{(j)}=\{y_1^{(j)},\ldots,y_{n_{\text{I}}^{(j)}}^{(j)}\}$ denote the subset of observations assigned to the first stage for construction $j$. Assuming $y_i^{(j)}\stackrel{\text{iid}}{\sim}N(\mu,\sigma^2)$, the likelihood is
\begin{equation*}
L(\mu,\sigma^2\mid D_{\text{I}}^{(j)})
=
\prod_{i=1}^{n_{\text{I}}^{(j)}}
\frac{1}{\sqrt{2\pi\sigma^2}}
\exp\left\{-\frac{(y_i^{(j)}-\mu)^2}{2\sigma^2}\right\}=(2\pi\sigma^2)^{-n_{\text{I}}^{(j)}/2}
\exp\left\{
-\frac{1}{2\sigma^2}
\sum_{i=1}^{n_{\text{I}}^{(j)}}(y_i^{(j)}-\mu)^2
\right\}.
\end{equation*}
Using the identity
\begin{equation*}
\sum_{i=1}^{n_{\text{I}}^{(j)}}(y_i^{(j)}-\mu)^2
=
\sum_{i=1}^{n_{\text{I}}^{(j)}}(y_i^{(j)}-\bar y_{\text{I}}^{(j)})^2
+
n_{\text{I}}^{(j)}(\bar y_{\text{I}}^{(j)}-\mu)^2,
\end{equation*}
where $\bar y_{\text{I}}^{(j)}=n_{\text{I}}^{(j)^{-1}}\sum_{i=1}^{n_{\text{I}}^{(j)}}y_i^{(j)}$ and $S_{\text{I}}^{2(j)}=(n_{\text{I}}^{(j)}-1)^{-1}\sum_{i=1}^{n_{\text{I}}^{(j)}}(y_i^{(j)}-\bar y_{\text{I}}^{(j)})^2$, we obtain
\begin{equation*}
L(\mu,\sigma^2\mid D_{\text{I}}^{(j)})
\propto
(\sigma^2)^{-n_{\text{I}}^{(j)}/2}
\exp\left\{
-\frac{
(n_{\text{I}}^{(j)}-1)S_{\text{I}}^{2(j)}
+
n_{\text{I}}^{(j)}(\bar y_{\text{I}}^{(j)}-\mu)^2
}{2\sigma^2}
\right\}.
\end{equation*}
Combining this likelihood with the prior $\pi(\mu,\sigma^2)\propto 1/\sigma^2$, the joint posterior kernel is
\begin{equation*}
\pi^{(j)}(\mu,\sigma^2\mid D_{\text{I}}^{(j)})
\propto
(\sigma^2)^{-(n_{\text{I}}^{(j)}/2+1)}
\exp\left\{
-\frac{
(n_{\text{I}}^{(j)}-1)S_{\text{I}}^{2(j)}
+
n_{\text{I}}^{(j)}(\bar y_{\text{I}}^{(j)}-\mu)^2
}{2\sigma^2}
\right\}.
\end{equation*}
This is the kernel of a Normal-Inverse-Gamma distribution. For fixed $\sigma^2$, the terms involving $\mu$ are $\exp\{-n_{\text{I}}^{(j)}(\mu-\bar y_{\text{I}}^{(j)})^2/(2\sigma^2)\}$. Therefore,
\begin{equation*}
\mu\mid\sigma^2,D_{\text{I}}^{(j)}
\sim
N\left(
\bar y_{\text{I}}^{(j)},
\frac{\sigma^2}{n_{\text{I}}^{(j)}}
\right).
\end{equation*}

To obtain the marginal posterior of $\sigma^2$, integrate the joint posterior kernel with respect to $\mu$. Since
\begin{equation*}
\int_{-\infty}^{\infty}
\exp\left\{
-\frac{n_{\text{I}}^{(j)}}{2\sigma^2}
(\mu-\bar y_{\text{I}}^{(j)})^2
\right\}
\,d\mu
=
\sqrt{\frac{2\pi\sigma^2}{n_{\text{I}}^{(j)}}},
\end{equation*}
the factor $(\sigma^2)^{1/2}$ changes the power of $\sigma^2$. Hence,
\begin{equation*}
\pi^{(j)}(\sigma^2\mid D_{\text{I}}^{(j)})
\propto
(\sigma^2)^{-(n_{\text{I}}^{(j)}+1)/2}
\exp\left\{
-\frac{(n_{\text{I}}^{(j)}-1)S_{\text{I}}^{2(j)}}{2\sigma^2}
\right\}.
\end{equation*}
This is the inverse-gamma kernel with $\alpha_{\text{I}}^{(j)}=(n_{\text{I}}^{(j)}-1)/2$ and $\beta_{\text{I}}^{(j)}=(n_{\text{I}}^{(j)}-1)S_{\text{I}}^{2(j)}/2$. Thus,
\begin{equation*}
\sigma^2\mid D_{\text{I}}^{(j)}
\sim
\IG\left(
\frac{n_{\text{I}}^{(j)}-1}{2},
\frac{(n_{\text{I}}^{(j)}-1)S_{\text{I}}^{2(j)}}{2}
\right).
\end{equation*}
Note that the Stage I posterior is proper when $n_{\text{I}}^{(j)}\geq 2$ and $(n_{\text{I}}^{(j)}-1)S_{\text{I}}^{2(j)}>0$. 

\subsection*{Stage II: Final Posterior Based on $D_{\text{II}}^{(j)}$}

Let $D_{\text{II}}^{(j)}=\{y_{1,\text{II}}^{(j)},\ldots,y_{n_{\text{II}}^{(j)},\text{II}}^{(j)}\}$ denote the data subset used in Stage II. The likelihood based on this subset is
\begin{equation*}
L(\mu,\sigma^2\mid D_{\text{II}}^{(j)})
\propto
(\sigma^2)^{-n_{\text{II}}^{(j)}/2}
\exp\left\{
-\frac{1}{2\sigma^2}
\sum_{y_i\in D_{\text{II}}^{(j)}}(y_i-\mu)^2
\right\}.
\end{equation*}
Let $\bar y_{\text{II}}^{(j)}=n_{\text{II}}^{(j)^{-1}}\sum_{y_i\in D_{\text{II}}^{(j)}}y_i$ and $S_{\text{II}}^{2(j)}=(n_{\text{II}}^{(j)}-1)^{-1}\sum_{y_i\in D_{\text{II}}^{(j)}}(y_i-\bar y_{\text{II}}^{(j)})^2$. Then
\begin{equation*}
\sum_{y_i\in D_{\text{II}}^{(j)}}(y_i-\mu)^2
=
(n_{\text{II}}^{(j)}-1)S_{\text{II}}^{2(j)}
+
n_{\text{II}}^{(j)}(\bar y_{\text{II}}^{(j)}-\mu)^2.
\end{equation*}

From Stage I, the interim posterior serving as the prior in Stage II is $\mu\mid\sigma^2\sim N(\mu_{\text{I}}^{(j)},\lambda_{\text{I}}^{2(j)}\sigma^2)$ and $\sigma^2\sim \IG(\alpha_{\text{I}}^{(j)},\beta_{\text{I}}^{(j)})$, where $\mu_{\text{I}}^{(j)}=\bar y_{\text{I}}^{(j)}$ and $\lambda_{\text{I}}^{2(j)}=1/n_{\text{I}}^{(j)}$. The joint density corresponding to this Stage I posterior is proportional to
\begin{equation*}
(\sigma^2)^{-(\alpha_{\text{I}}^{(j)}+3/2)}
\exp\left\{
-\frac{1}{\sigma^2}
\left[
\beta_{\text{I}}^{(j)}
+
\frac{(\mu-\mu_{\text{I}}^{(j)})^2}{2\lambda_{\text{I}}^{2(j)}}
\right]
\right\}.
\end{equation*}
Multiplying by the Stage II likelihood gives the joint posterior kernel
\begin{equation*}
\pi^{\star(j)}(\mu,\sigma^2\mid D_{\text{I}}^{(j)},D_{\text{II}}^{(j)})
\propto
(\sigma^2)^{-(\alpha_{\text{I}}^{(j)}+n_{\text{II}}^{(j)}/2+3/2)}
\exp\left\{
-\frac{Q(\mu)}{2\sigma^2}
\right\},
\end{equation*}
where
\begin{equation*}
Q(\mu)
=
\frac{1}{\lambda_{\text{I}}^{2(j)}}(\mu-\mu_{\text{I}}^{(j)})^2
+
n_{\text{II}}^{(j)}(\mu-\bar y_{\text{II}}^{(j)})^2
+
(n_{\text{II}}^{(j)}-1)S_{\text{II}}^{2(j)}
+
2\beta_{\text{I}}^{(j)}.
\end{equation*}
Since $1/\lambda_{\text{I}}^{2(j)}=n_{\text{I}}^{(j)}$ and $\mu_{\text{I}}^{(j)}=\bar y_{\text{I}}^{(j)}$, the terms involving $\mu$ are $n_{\text{I}}^{(j)}(\mu-\bar y_{\text{I}}^{(j)})^2+n_{\text{II}}^{(j)}(\mu-\bar y_{\text{II}}^{(j)})^2$. Expanding these terms gives
\begin{align*}
&n_{\text{I}}^{(j)}(\mu-\bar y_{\text{I}}^{(j)})^2
+
n_{\text{II}}^{(j)}(\mu-\bar y_{\text{II}}^{(j)})^2 \\
&=
\left(n_{\text{I}}^{(j)}+n_{\text{II}}^{(j)}\right)\mu^2
-
2\mu
\left(
 n_{\text{I}}^{(j)}\bar y_{\text{I}}^{(j)}
+
n_{\text{II}}^{(j)}\bar y_{\text{II}}^{(j)}
\right) \\
&\quad+
n_{\text{I}}^{(j)}(\bar y_{\text{I}}^{(j)})^2
+
n_{\text{II}}^{(j)}(\bar y_{\text{II}}^{(j)})^2.
\end{align*}
Define
\begin{equation*}
\mu_{\text{II}}^{(j)}
=
\frac{
n_{\text{I}}^{(j)}\bar y_{\text{I}}^{(j)}
+
n_{\text{II}}^{(j)}\bar y_{\text{II}}^{(j)}
}{
n_{\text{I}}^{(j)}+n_{\text{II}}^{(j)}
}.
\end{equation*}
Then $n_{\text{I}}^{(j)}\bar y_{\text{I}}^{(j)}+n_{\text{II}}^{(j)}\bar y_{\text{II}}^{(j)}=(n_{\text{I}}^{(j)}+n_{\text{II}}^{(j)})\mu_{\text{II}}^{(j)}$. Completing the square gives
\begin{align*}
&n_{\text{I}}^{(j)}(\mu-\bar y_{\text{I}}^{(j)})^2
+
n_{\text{II}}^{(j)}(\mu-\bar y_{\text{II}}^{(j)})^2 \\
&=
\left(n_{\text{I}}^{(j)}+n_{\text{II}}^{(j)}\right)
(\mu-\mu_{\text{II}}^{(j)})^2 \\
&\quad+
\frac{
n_{\text{I}}^{(j)}n_{\text{II}}^{(j)}
}{
n_{\text{I}}^{(j)}+n_{\text{II}}^{(j)}
}
\left(
\bar y_{\text{I}}^{(j)}-\bar y_{\text{II}}^{(j)}
\right)^2.
\end{align*}
Therefore,
\begin{align*}
Q(\mu)
&=
\left(n_{\text{I}}^{(j)}+n_{\text{II}}^{(j)}\right)
(\mu-\mu_{\text{II}}^{(j)})^2 \\
&\quad+
\frac{
n_{\text{I}}^{(j)}n_{\text{II}}^{(j)}
}{
n_{\text{I}}^{(j)}+n_{\text{II}}^{(j)}
}
\left(
\bar y_{\text{I}}^{(j)}-\bar y_{\text{II}}^{(j)}
\right)^2 \\
&\quad+
(n_{\text{II}}^{(j)}-1)S_{\text{II}}^{2(j)}
+
2\beta_{\text{I}}^{(j)}.
\end{align*}
It follows that
\begin{equation*}
\mu\mid\sigma^2,D_{\text{I}}^{(j)},D_{\text{II}}^{(j)}
\sim
N\left(
\mu_{\text{II}}^{(j)},
\lambda_{\text{II}}^{2(j)}\sigma^2
\right),
\end{equation*}
where $\lambda_{\text{II}}^{2(j)}=1/(n_{\text{I}}^{(j)}+n_{\text{II}}^{(j)})$. The marginal posterior of $\sigma^2$ is
\begin{equation*}
\sigma^2\mid D_{\text{I}}^{(j)},D_{\text{II}}^{(j)}
\sim
\IG\left(
\alpha_{\text{II}}^{(j)},
\beta_{\text{II}}^{(j)}
\right),
\end{equation*}
where
\begin{equation*}
\alpha_{\text{II}}^{(j)}
=
\alpha_{\text{I}}^{(j)}
+
\frac{n_{\text{II}}^{(j)}}{2}
=
\frac{
n_{\text{I}}^{(j)}+n_{\text{II}}^{(j)}-1
}{2},
\end{equation*}
and
\begin{equation*}
\beta_{\text{II}}^{(j)}
=
\beta_{\text{I}}^{(j)}
+
\frac{(n_{\text{II}}^{(j)}-1)S_{\text{II}}^{2(j)}}{2}
+
\frac{
n_{\text{I}}^{(j)}n_{\text{II}}^{(j)}
}{
2\left(n_{\text{I}}^{(j)}+n_{\text{II}}^{(j)}\right)
}
\left(
\bar y_{\text{I}}^{(j)}-\bar y_{\text{II}}^{(j)}
\right)^2.
\end{equation*}

\subsection*{Stage III: Posterior Predictive Distribution Based on $D_{\text{II}}^{(j)}$}

From Stage II, the final posterior distribution is given by
$$
\mu\mid\sigma^2,D_{\text{I}}^{(j)},D_{\text{II}}^{(j)}
\sim
N(\mu_{\text{II}}^{(j)},\lambda_{\text{II}}^{2(j)}\sigma^2),
\qquad
\sigma^2\mid D_{\text{I}}^{(j)},D_{\text{II}}^{(j)}
\sim
\IG(\alpha_{\text{II}}^{(j)},\beta_{\text{II}}^{(j)}).
$$

We now derive the posterior predictive distribution of a future observation $Y_{\text{new}}$ based on the final posterior obtained in Stage II. Conditional on $(\mu,\sigma^2)$, assume that $Y_{\text{new}}\mid\mu,\sigma^2\sim N(\mu,\sigma^2)$ and that $Y_{\text{new}}$ is conditionally independent of the observed data. Thus, $\pi(y_{\text{new}}\mid\mu,\sigma^2)=(2\pi\sigma^2)^{-1/2}\exp\{-(y_{\text{new}}-\mu)^2/(2\sigma^2)\}$.

The posterior predictive distribution is defined by
\begin{equation*}
\pi(y_{\text{new}}\mid D_{\text{I}}^{(j)},D_{\text{II}}^{(j)})
=
\int_0^\infty
\int_{-\infty}^{\infty}
\pi(y_{\text{new}}\mid\mu,\sigma^2)
\pi^{\star(j)}(\mu,\sigma^2\mid D_{\text{I}}^{(j)},D_{\text{II}}^{(j)})
\,d\mu\,d\sigma^2.
\end{equation*}

First, we integrate over $\mu$ conditional on $\sigma^2$. Since
$$
Y_{\text{new}}\mid\mu,\sigma^2\sim N(\mu,\sigma^2),
\qquad
\mu\mid\sigma^2,D_{\text{I}}^{(j)},D_{\text{II}}^{(j)}
\sim N(\mu_{\text{II}}^{(j)},\lambda_{\text{II}}^{2(j)}\sigma^2),
$$
the convolution of the two normal distributions gives
\begin{equation*}
Y_{\text{new}}\mid\sigma^2,D_{\text{I}}^{(j)},D_{\text{II}}^{(j)}
\sim
N\left(
\mu_{\text{II}}^{(j)},
\sigma^2\left(1+\lambda_{\text{II}}^{2(j)}\right)
\right).
\end{equation*}

It remains to integrate out $\sigma^2$. Therefore,
\begin{equation*}
\pi(y_{\text{new}}\mid D_{\text{I}}^{(j)},D_{\text{II}}^{(j)})
=
\int_0^\infty
N\left(
y_{\text{new}};
\mu_{\text{II}}^{(j)},
\sigma^2\left(1+\lambda_{\text{II}}^{2(j)}\right)
\right)
\pi(\sigma^2\mid D_{\text{I}}^{(j)},D_{\text{II}}^{(j)})\,d\sigma^2.
\end{equation*}
Using the standard identity that if $X\mid\sigma^2\sim N(m,c\sigma^2)$ and $\sigma^2\sim\IG(\alpha,\beta)$, then $X\sim t_{2\alpha}(m,\sqrt{c\beta/\alpha})$, we obtain
\begin{equation*}
Y_{\text{new}}\mid D_{\text{I}}^{(j)},D_{\text{II}}^{(j)}
\sim
t_{2\alpha_{\text{II}}^{(j)}}
\left(
\mu_{\text{II}}^{(j)},
\sqrt{
\frac{\beta_{\text{II}}^{(j)}}{\alpha_{\text{II}}^{(j)}}
\left(1+\lambda_{\text{II}}^{2(j)}\right)
}
\right).
\end{equation*}
Here $t_\nu(m,s)$ denotes a Student-$t$ distribution with degrees of freedom $\nu$, location $m$, and scale parameter $s$. Therefore, the posterior predictive mean is $\mu_{\text{II}}^{(j)}$, provided the mean exists.

\subsection*{Marginal Relative Belief Ratio for $\mu$}

For the unknown-variance normal model, the relative belief ratio for $\mu_0$ must be computed using the marginal prior and posterior densities of $\mu$. It is not generally correct to average conditional normal density ratios over posterior draws of $\sigma^2$.

We first derive the marginal distribution of $\mu$ under a generic Normal-Inverse-Gamma distribution. Suppose $\mu\mid\sigma^2\sim N(m,\lambda^2\sigma^2)$ and $\sigma^2\sim \IG(\alpha,\beta)$. Then the marginal density of $\mu$ is
\begin{equation*}
\pi(\mu)
=
\int_0^\infty
\frac{1}{\sqrt{2\pi\lambda^2\sigma^2}}
\exp\left\{
-\frac{(\mu-m)^2}{2\lambda^2\sigma^2}
\right\}
\frac{\beta^\alpha}{\Gamma(\alpha)}
(\sigma^2)^{-\alpha-1}
\exp\left\{-\frac{\beta}{\sigma^2}\right\}
\,d\sigma^2.
\end{equation*}
Combining terms gives
\begin{equation*}
\pi(\mu)
=
\frac{\beta^\alpha}{\Gamma(\alpha)\sqrt{2\pi\lambda^2}}
\int_0^\infty
(\sigma^2)^{-(\alpha+3/2)}
\exp\left\{
-\frac{1}{\sigma^2}
\left[
\beta+
\frac{(\mu-m)^2}{2\lambda^2}
\right]
\right\}
\,d\sigma^2.
\end{equation*}
Using the standard inverse-gamma integral, this becomes a Student-$t$ density with degrees of freedom $2\alpha$, location $m$, and scale $\sqrt{(\beta/\alpha)\lambda^2}$. Therefore, $\mu\sim t_{2\alpha}(m,\sqrt{(\beta/\alpha)\lambda^2})$.

Applying this result to the Stage I distribution gives the marginal prior density of $\mu$:
\begin{equation*}
\pi_{\text{I}}(\mu)
=
 t_{2\alpha_{\text{I}}}
\left(
\mu;
\mu_{\text{I}},
\sqrt{
\frac{\beta_{\text{I}}}{\alpha_{\text{I}}}
\lambda_{\text{I}}^2
}
\right).
\end{equation*}
Similarly, the Stage II marginal posterior density of $\mu$ is
\begin{equation*}
\pi_{\text{II}}(\mu\mid D_{\text{I}},D_{\text{II}})
=
 t_{2\alpha_{\text{II}}}
\left(
\mu;
\mu_{\text{II}},
\sqrt{
\frac{\beta_{\text{II}}}{\alpha_{\text{II}}}
\lambda_{\text{II}}^2
}
\right).
\end{equation*}
Here $t_\nu(x;m,s)$ denotes the density of a Student-$t$ distribution with degrees of freedom $\nu$, location $m$, and scale $s$, evaluated at $x$.

Thus, the marginal relative belief ratio at $\mu_0$ is $RB(\mu_0\mid D_{\text{II}})=\pi_{\text{II}}(\mu_0\mid D_{\text{I}},D_{\text{II}})/\pi_{\text{I}}(\mu_0)$. Equivalently,
\begin{equation*}
RB(\mu_0\mid D_{\text{II}})
=
\frac{
 t_{2\alpha_{\text{II}}}
\left(
\mu_0;
\mu_{\text{II}},
\sqrt{
\dfrac{\beta_{\text{II}}}{\alpha_{\text{II}}}
\lambda_{\text{II}}^2
}
\right)
}{
 t_{2\alpha_{\text{I}}}
\left(
\mu_0;
\mu_{\text{I}},
\sqrt{
\dfrac{\beta_{\text{I}}}{\alpha_{\text{I}}}
\lambda_{\text{I}}^2
}
\right)
}.
\end{equation*}
This is the formula used in the main text.

\subsection*{Strength of Evidence Based on Marginal Densities}

The strength associated with $RB(\mu_0\mid D_{\text{II}})$ is
\begin{equation*}
\operatorname{Strength}(\mu_0\mid D_{\text{II}})
=
\Pi_{\text{II}}
\left\{
\mu:
RB(\mu\mid D_{\text{II}})
\leq
RB(\mu_0\mid D_{\text{II}})
\mid D_{\text{I}},D_{\text{II}}
\right\}.
\end{equation*}
This probability is computed with respect to the Stage II marginal posterior distribution of $\mu$. In practice, it can be evaluated by Monte Carlo simulation. Specifically, draw
\begin{equation*}
\mu^{(1)},\ldots,\mu^{(M)}
\sim
 t_{2\alpha_{\text{II}}}
\left(
\mu_{\text{II}},
\sqrt{
\frac{\beta_{\text{II}}}{\alpha_{\text{II}}}
\lambda_{\text{II}}^2
}
\right).
\end{equation*}
For each draw, compute $RB(\mu^{(m)}\mid D_{\text{II}})=\pi_{\text{II}}(\mu^{(m)}\mid D_{\text{I}},D_{\text{II}})/\pi_{\text{I}}(\mu^{(m)})$. Then
\begin{equation*}
\widehat{\operatorname{Strength}}(\mu_0\mid D_{\text{II}})
=
\frac{1}{M}
\sum_{m=1}^M
\mathbf{1}
\left\{
RB(\mu^{(m)}\mid D_{\text{II}})
\leq
RB(\mu_0\mid D_{\text{II}})
\right\}.
\end{equation*}

\subsection*{Conditional Normal Strength Formula}

Although the analysis in the main paper uses the marginal Student-$t$ relative belief ratio, it is useful to record the conditional normal calculation because it clarifies the geometry of the evidence set when $\sigma^2$ is treated as fixed. Conditional on $\sigma^2$, the Stage I regularized prior and Stage II posterior distributions of $\mu$ are $\mu\mid\sigma^2\sim N(\mu_{\text{I}},\lambda_{\text{I}}^2\sigma^2)$ and $\mu\mid D_{\text{I}},D_{\text{II}},\sigma^2\sim N(\mu_{\text{II}},\lambda_{\text{II}}^2\sigma^2)$.
The conditional relative belief ratio is
\begin{align*}
RB_c(\mu\mid D_{\text{II}},\sigma^2)
&=
\frac{
\dfrac{1}{\lambda_{\text{II}}\sigma}
\phi\left(
\dfrac{\mu-\mu_{\text{II}}}{\lambda_{\text{II}}\sigma}
\right)
}{
\dfrac{1}{\lambda_{\text{I}}\sigma}
\phi\left(
\dfrac{\mu-\mu_{\text{I}}}{\lambda_{\text{I}}\sigma}
\right)
} \\
&=
\frac{\lambda_{\text{I}}}{\lambda_{\text{II}}}
\exp\left\{
-\frac{1}{2\sigma^2}
\left[
\frac{(\mu-\mu_{\text{II}})^2}{\lambda_{\text{II}}^2}
-
\frac{(\mu-\mu_{\text{I}})^2}{\lambda_{\text{I}}^2}
\right]
\right\}.
\end{align*}
Let $c=RB_c(\mu_0\mid D_{\text{II}},\sigma^2)$. Then $RB_c(\mu\mid D_{\text{II}},\sigma^2)\leq c$ is equivalent to
\begin{equation*}
\frac{(\mu-\mu_{\text{II}})^2}{\lambda_{\text{II}}^2}
-
\frac{(\mu-\mu_{\text{I}})^2}{\lambda_{\text{I}}^2}
\geq
\frac{(\mu_0-\mu_{\text{II}})^2}{\lambda_{\text{II}}^2}
-
\frac{(\mu_0-\mu_{\text{I}})^2}{\lambda_{\text{I}}^2}.
\end{equation*}
Using $\lambda_{\text{I}}^2=1/n_{\text{I}}$ and $\lambda_{\text{II}}^2=1/(n_{\text{I}}+n_{\text{II}})$, the left-hand side is a quadratic function in $\mu$ with center $\{(n_{\text{I}}+n_{\text{II}})\mu_{\text{II}}-n_{\text{I}}\mu_{\text{I}}\}/n_{\text{II}}$. Since $\mu_{\text{II}}=\{n_{\text{I}}\mu_{\text{I}}+n_{\text{II}}\bar y_{\text{II}}\}/(n_{\text{I}}+n_{\text{II}})$, this center is $\bar y_{\text{II}}$. Hence,
\begin{equation*}
\left\{
\mu:
RB_c(\mu\mid D_{\text{II}},\sigma^2)
\leq
RB_c(\mu_0\mid D_{\text{II}},\sigma^2)
\right\}
=
\left\{
\mu:
|\mu-\bar y_{\text{II}}|
\geq
|\mu_0-\bar y_{\text{II}}|
\right\}.
\end{equation*}
Therefore, conditionally on $\sigma^2$,
\begin{align*}
\operatorname{Strength}_c(\mu_0\mid D_{\text{II}},\sigma^2)
&=
P\left(
|\mu-\bar y_{\text{II}}|
\geq
|\mu_0-\bar y_{\text{II}}|
\mid D_{\text{I}},D_{\text{II}},\sigma^2
\right) \\
&=
1-\Phi\left(
\frac{
\bar y_{\text{II}}+|\bar y_{\text{II}}-\mu_0|-\mu_{\text{II}}
}{
\lambda_{\text{II}}\sigma
}
\right) \\
&\quad+
\Phi\left(
\frac{
\bar y_{\text{II}}-|\bar y_{\text{II}}-\mu_0|-\mu_{\text{II}}
}{
\lambda_{\text{II}}\sigma
}
\right).
\end{align*}
This conditional expression is not the final strength used for the unknown-variance analysis in the main text. In the unknown-variance case, the reported relative belief ratio and strength are based on the marginal Student-$t$ densities of $\mu$ described above.


\begin{thebibliography}{999}

\bibitem{AAA2020}
Abdelrazeq, I., Al-Labadi, L., and Alzaatreh, A. (2020).
On one-sample Bayesian tests for the mean.
\textit{Statistics}, 54, 424--440.

\bibitem{ACFLW2022}
Al-Labadi, L., Cheng, Y., Fazeli-Asl, F., Lim, K., and Weng, Y. (2022).
A Bayesian one-sample test for proportion.
\textit{Stats}, 5, 1242--1253.

\bibitem{ACLD2023}
Al-Labadi, L., Ciur, P., Lim, K., and Dimovic, M. (2023).
Assessing multinomial distributions with a Bayesian approach.
\textit{Mathematics}, 11(13), 3007.

\bibitem{AAE2025}
Al-Labadi, L., Alzaatreh, A., and Evans, M. (2025).
How to measure statistical evidence and its strength: Bayes factors or relative belief ratios?
\textit{Canadian Journal of Statistics}, 53(4), e70015.

\bibitem{B1979}
Bernardo, J. M. (1979).
Reference posterior distributions for Bayesian inference.
\textit{Journal of the Royal Statistical Society: Series B}, 41(2), 113--147.

\bibitem{B1985}
Berger, J. O. (1985).
\textit{Statistical Decision Theory and Bayesian Analysis}.
Springer.

\bibitem{BBS2024}
Berger, J. O., Bernardo, J. M., and Sun, D. (2024).
\textit{Objective Bayesian Inference}.
World Scientific.

\bibitem{BP2004}
Berger, J. O., and Pericchi, L. R. (2004).
Training samples in objective Bayesian model selection.
\textit{The Annals of Statistics}, 32(3), 841--869.

\bibitem{BP1996}
{
Berger, J. O., and Pericchi, L. R. (1996).
The intrinsic Bayes factor for model selection and prediction.
\textit{Journal of the American Statistical Association}, 91(433), 109--122.
}

\bibitem{B2009}
Bluman, A. G. (2009).
\textit{Elementary Statistics: A Step-by-Step Approach} (7th ed.).
McGraw-Hill.

\bibitem{D1984}
Dawid, A. P. (1984).
Present position and potential developments: Some personal views: Statistical theory: The prequential approach.
\textit{Journal of the Royal Statistical Society: Series A}, 147(2), 278--292.

\bibitem{DGM1997}
Dey, D. K., Ghosh, J. K., and Mueller, P. (1997).
\textit{Practical Nonparametric and Semiparametric Bayesian Statistics}.
Springer.

\bibitem{DZ2009}
Dembo, A., and Zeitouni, O. (2009).
\textit{Large Deviations Techniques and Applications}.
Springer.

\bibitem{EM2006}
Evans, M., and Moshonov, H. (2006).
Checking for prior-data conflict.
\textit{Bayesian Analysis}, 1(4), 893--914.

\bibitem{EJ2011}
Evans, M., and Jang, G. H. (2011).
Weak informativity and the information in prior distributions.
\textit{Statistical Science}, 26(3), 423--439.

\bibitem{E2015}
Evans, M. (2015).
\textit{Measuring Statistical Evidence Using Relative Belief}.
CRC Press.

\bibitem{EV2018}
Etz, A., and Vandekerckhove, J. (2018).
Introduction to Bayesian inference for psychology.
\textit{Psychonomic Bulletin \& Review}, 25(1), 5--34.

\bibitem{GMS1996}
Gelman, A., Meng, X. L., and Stern, H. (1996).
Posterior predictive assessment of model fitness via realized discrepancies.
\textit{Statistica Sinica}, 6, 733--760.

\bibitem{GC2005}
Garc\'ia-Donato, G., and Chen, M.-H. (2005).
Calibrating Bayes factors under prior predictive distributions.
\textit{Statistica Sinica}, 15, 359--380.

\bibitem{GCSDVR2013}
Gelman, A., Carlin, J. B., Stern, H. S., Dunson, D. B., Vehtari, A., and Rubin, D. B. (2013).
\textit{Bayesian Data Analysis} (3rd ed.).
Chapman \& Hall/CRC.

\bibitem{IL1994}
Ibrahim, J. G., and Laud, P. W. (1994).
On Bayesian analysis of generalized linear models using Jeffreys's prior.
\textit{Journal of the American Statistical Association}, 89(427), 1151--1163.

\bibitem{J1961}
Jeffreys, H. (1961).
\textit{Theory of Probability} (3rd ed.).
Clarendon Press.

\bibitem{J2005}
Johnson, V. E. (2005).
Bayes factors based on test statistics.
\textit{Journal of the Royal Statistical Society: Series B}, 67, 689--701.

\bibitem{KR1995}
Kass, R. E., and Raftery, A. E. (1995).
Bayes factors.
\textit{Journal of the American Statistical Association}, 90, 773--795.

\bibitem{KW1996}
Kass, R. E., and Wasserman, L. (1996).
The selection of prior distributions by formal rules.
\textit{Journal of the American Statistical Association}, 91, 1343--1370.

\bibitem{M2007}
Murphy, K. P. (2007).
Conjugate Bayesian analysis of the Gaussian distribution.
Technical report, University of British Columbia.
\url{https://www.cs.ubc.ca/~murphyk/Papers/bayesGauss.pdf}

\bibitem{MHK2010}
Mulder, J., Hoijtink, H., and Klugkist, I. (2010).
Equality and inequality constrained multivariate linear models.
\textit{Journal of Statistical Planning and Inference}, 140, 887--906.

\bibitem{MDH2012}
Mulder, J., de Leeuw, C., and Hoijtink, H. (2012).
BIEMS: A Fortran 90 program for calculating Bayes factors.
\textit{Journal of Statistical Software}, 46.

\bibitem{MRJUFL2022}
Morey, R. D., Rouder, J. N., Jamil, T., Urbanek, S., Forner, K., and Ly, A. (2022).
Package \texttt{BayesFactor}.
\url{https://cran.r-project.org/web/packages/BayesFactor/BayesFactor.pdf}

\bibitem{N2014}
Nuzzo, R. (2014).
Scientific method: Statistical errors.
\textit{Nature}, 506, 150--152.

\bibitem{O1995}
O'Hagan, A. (1995).
Fractional Bayes factors for model comparison.
\textit{Journal of the Royal Statistical Society: Series B}, 57, 99--138.

\bibitem{Robbins1956}
Robbins, H. (1956).
An empirical Bayes approach to statistics.
In \textit{Proceedings of the Third Berkeley Symposium on Mathematical Statistics and Probability}, Vol. 1, 157--164.
University of California Press.

\bibitem{R2007}
Robert, C. P. (2007).
\textit{The Bayesian Choice}.
Springer.

\bibitem{RSSMI2009}
Rouder, J. N., Speckman, P. L., Sun, D., Morey, R. D., and Iverson, G. (2009).
Bayesian $t$-tests for accepting and rejecting the null hypothesis.
\textit{Psychonomic Bulletin \& Review}, 16, 225--237.

\bibitem{S1974}
Stone, M. (1974).
Cross-validatory choice and assessment of statistical predictions.
\textit{Journal of the Royal Statistical Society: Series B}, 36(2), 111--147.

\bibitem{SBB2001}
Sellke, T., Bayarri, M. J., and Berger, J. O. (2001).
Calibration of $p$-values for precise null hypotheses.
\textit{The American Statistician}, 55, 62--71.

\bibitem{T2021}
Taraldsen, G. (2021).
Improper priors and improper posteriors.
\textit{Scandinavian Journal of Statistics}, 48(3), 702--720.

\bibitem{VGG2017}
Vehtari, A., Gelman, A., and Gabry, J. (2017).
Practical Bayesian model evaluation using leave-one-out cross-validation and WAIC.
\textit{Statistics and Computing}, 27, 1413--1426.

\bibitem{VW1995}
{
Verdinelli, I., and Wasserman, L. (1995).
Computing Bayes factors using a generalization of the Savage--Dickey density ratio.
\textit{Journal of the American Statistical Association}, 90(430), 614--618.
}

\bibitem{WL2016}
Wasserstein, R. L., and Lazar, N. A. (2016).
The ASA's statement on $p$-values.
\textit{The American Statistician}, 70, 129--133.

\bibitem{V1998}
van der Vaart, A. W. (1998).
\textit{Asymptotic Statistics}.
Cambridge University Press.

\bibitem{VM1947}
von Mises, R. (1947).
On the asymptotic distribution of posterior probabilities.
\textit{Annals of Mathematical Statistics}, 18, 309--348.

\end{thebibliography}
\end{document}